\documentclass{aa}  

\usepackage{lineno}
\usepackage[english]{babel}
\usepackage{xcolor}
\usepackage{graphicx}
\usepackage{txfonts}
\usepackage{amsmath}
\usepackage{lastpage}
\newcommand{\CONAN}{{\tt CONAN}\xspace}

\usepackage[colorlinks=true, allcolors=blue]{hyperref}

\begin{document} 

   \title{The CARMENES search for exoplanets around M dwarfs\thanks{\email{perger@ice.csic.es}}}
   \subtitle{Two planets orbiting the M dwarf TOI-2285 that probe the radius valley}

   \author{
     M.\,Perger\inst{1,2} 
\and A.\,Psaridi\inst{1,2}   
\and S.\,Dreizler\inst{3} 
\and G.\,Anglada-Escud\'e \inst{1,2}
\and J.\,C.\,Morales\inst{1,2}  
\and I.\,Ribas\inst{1,2}  
\and J.\,A.~Caballero\inst{4}
\and C.\,Cifuentes\inst{4}  
\and E.\,Herrero\inst{2}    
\and E.\,Marfil\inst{5}   
\and E.\,Nagel\inst{3}  
\and E.\,Pall\'e\inst{6,7}  
\and H.\,M.\,Tabernero\inst{1,2} 
\and P.\,J.~Amado\inst{8} 
\and P.\,Chaturvedi\inst{9,10}
\and A.\,Guijarro Rom\'an\inst{11}  
\and A.\,P.\,Hatzes\inst{10}
\and Th.\,Henning\inst{12}
\and R.\,Luque\inst{8} 
\and U.\,Merino\inst{1,2}   
\and D.\,Montes\inst{13} 
\and F.\,Murgas\inst{6,7} 
\and G.\,Nowak\inst{14} 
\and A.\,Quirrenbach\inst{15} 
\and A.\,~Reiners\inst{3}   
\and A.\,Schweitzer\inst{16}           
}
\institute{
\inst{1}Institut de Ci\`encies de l'Espai (CSIC), c/ de Can Magrans s/n, Campus UAB, 08193 Bellaterra, Barcelona, Spain\\    
\inst{2}Institut d'Estudis Espacials de Catalunya (IEEC), 08860 Castelldefels, Barcelona, Spain\\
\inst{3}Institut f\"ur Astrophysik und Geophysik, Georg-August-Universit\"at G\"ottingen, Friedrich-Hund-Platz 1, 37077 G\"ottingen, Germany\\
\inst{4}Centro de Astrobiolog\'ia (CSIC-INTA), Camino Bajo del Castillo s/n, Campus ESAC, 28692 Villanueva de la Ca\~nada, Madrid, Spain\\
\inst{5}Departamento de Ingenier\'ia Topogr\'afica y Cartograf\'ia, ETSI en Topograf\'ia, Geodesia y Cartograf\'ia, Universidad Polit\'ecnica de Madrid, 28031 Madrid, Spain\\
\inst{6}Instituto de Astrof\'isica de Canarias, 38205 La Laguna, Tenerife, Spain\\
\inst{7}Departamento de Astrof\'isica, Universidad de La Laguna, 38206 La Laguna, Tenerife, Spain\\
\inst{8}Instituto de Astrof\'isica de Andaluc\'ia (CSIC), Glorieta de la Astronom\'ia s/n, 18008 Granada, Spain\\
\inst{9}Department of Astronomy and Astrophysics, Tata Institute of Fundamental Research, 400005 Mumbai, India \\
\inst{10}Th\"uringer Landessternwarte Tautenburg, Sternwarte 5, 07778 Tautenburg, Germany\\
\inst{11}Centro Astron\'omico Hispano en Andaluc\'ia, Observatorio Astron\'omico de Calar Alto, Sierra de los Filabres, 04550 G\'ergal, Almer\'ia, Spain\\
\inst{12}Max-Planck-Institut f\"ur Astronomie, K\"onigstuhl 17, 69117 Heidelberg, Germany\\
\inst{13}Departamento de F\'isica de la Tierra y Astrof\'isica \& IPARCOS Instituto de F\'isica de Part\'iculas y del Cosmos, Facultad de Ciencias F\'isicas, Universidad Complutense de Madrid, Plaza de Ciencias 1, 28400 Madrid, Spain\\
\inst{14}Institute of Astronomy, Faculty of Physics, Astronomy and Informatics, Nicolaus Copernicus University, Grudzi\c{a}dzka 5, 87-100 Toru\'n, Poland\\
\inst{15}Landessternwarte, Zentrum f\"ur Astronomie der Universit\"at Heidelberg, K\"onigstuhl 12, 69117 Heidelberg, Germany\\
\inst{16}Hamburger Sternwarte, Gojenbergsweg 112, 21029 Hamburg, Germany
}

   \date{Received 6 October 2025 / Accepted 2 December 2026}

  \abstract
   {Building a sample of planets with measured masses and radii is key to understanding the planetary population at the boundary between super-Earths and mini-Neptunes.}
   {Our goal was to constrain the masses of the two exoplanet candidates orbiting the M dwarf TOI-2285, which were previously validated using data from the TESS space mission.}
   {We obtained high-resolution spectroscopy with the CARMENES spectrograph, and we complemented the data with contemporaneous photometry from the Telescopi Joan Or\'o for a total span of about 600\,d of observation. Precise radial velocities and activity indicators were extracted, analysed, and combined with archival data using a correlated noise model in the Gaussian Processes framework.}
   {The radial velocity signals of TOI-2285\,b and c, with orbital periods of 13.64\,d and 9.67\,d and radii of 1.7 and 1.5\,R$_{\oplus}$, were not significantly detected. However, the new measurements allowed us to determine more precise system parameters and resulted in upper limits to the masses ($<3.3$ and $<3.8$\,M$_{\oplus}$ with 99.7\% confidence) and densities ($<3.8$ and $<9.3$\,g\,cm$^{-3}$ with 99.7\% confidence) of the planets.}
   {TOI-2285\,b is located in the middle of the radius valley. It has a density below Earth's, with a water content $>45$\% and with a likely inflated radius due to water steam in its volatile layers. TOI-2285\,c lies near the peak of the planet radius distribution for super-Earths.}


\maketitle
\nolinenumbers

\section{Introduction}

The detection of low-mass exoplanets around nearby low-mass dwarfs using the radial velocity (RV) and transit methods has been a productive area of research in the past three decades. Detections of low-mass exoplanets include the planetary systems of Proxima Centauri \citep{2016Natur.536..437A}, Barnard's Star \citep{2024A&A...690A..79G}, GJ\,887 \citep{2020Sci...368.1477J}, Teegarden's Star \citep{2019A&A...627A..49Z,2024A&A...684A.117D}, Ross\,128 \citep{2018A&A...613A..25B}, and Luyten's Star \citep{2017A&A...602A..88A}. Some of these planets orbit at short distances from their host stars and have surface equilibrium temperatures that place them in the habitable zone \citep{1993Icar..101..108K}. The transit method requires that the line of sight be approximately aligned with the plane of the orbit. With this technique, high-interest systems were detected such as the seven terrestrial planets of TRAPPIST-1 \citep{2016Natur.533..221G, 2017Natur.542..456G}, the planets orbiting LHS~1140 \citep{2017Natur.544..333D}, and the nearby GJ\,486\,b \citep{2021Sci...371.1038T}. The Kepler \citep{2011ApJ...728..117B} and Transiting Exoplanet Survey Satellite \citep[TESS;][]{2015JATIS...1a4003R} missions have provided a large number of transiting planet detections and have made significant contributions to the study of low-mass star exoplanet populations. 

The Kepler mission exoplanet sample, resulting from photometric observations of over 150\,000 stars, shows an increasing trend of the fraction of stars with planets and the planet multiplicity with decreasing stellar temperature \citep[e.g.][]{2020AJ....159..164Y, 2021AJ....161...16H}. The fraction of stars with effective temperatures below 5000\,K and hosting planets is around 75\%, and some orbit within the stellar habitable zone \citep{2010Sci...330..653H, 2021A&A...653A.114S, 2025A&A...696A.101K}. The RV follow-up of a subset of these planets has revealed masses of a few Earth masses. The TESS mission sampled the hot to temperate orbital range of most nearby M-type dwarfs, thus producing a significant number of candidates amenable to more detailed characterisation. Examples include GJ\,357\,d \citep{2019A&A...628A..39L} and GJ\,486\,b \citep{2022A&A...665A.120C}. The apparent brightness of these targets allows for ground-based Doppler spectroscopy, through which masses can be obtained, and enables measurement of their possible atmospheres \citep[e.g. \textit{James Webb} Space Telescope, JWST;][]{2023PASP..135f8001G}, as has been done for K2-18\,b \citep{2023ApJ...956L..13M}, TOI-270\,d \citep{2024A&A...683L...2H}, TOI-836\,b \citep{2024AJ....167..216A, 2024AJ....168...77W}, and TOI-776\,b \citep{2025AJ....169..142A, 2025AJ....169..249T}. However, frequently strong stellar activity from the low-mass host stars and the presence of atmospheric clouds and hazes pose significant challenges for detection and atmospheric characterisation \citep{2005MNRAS.364..649F}.

From population studies of Kepler exoplanets, significant features can be observed in the distributions of their radii, orbital separations, and masses. One such feature is the so-called radius valley \citep{2017AJ....154..109F, 2018AJ....156..264F, 2018MNRAS.479.4786V}. It is characterised by a relative paucity of planets with radii between 1.5 and 2.0\,R$_{\oplus}$, orbital periods shorter than 100\,d, and densities around 5\,g\,cm$^{-3}$. The radius valley has also been proposed to relate to three distinct planet populations, namely, rocky super-Earths mostly composed of silicates and iron, water worlds consisting of roughly 50\% rocky material and 50\% water ice, and sub-Neptunes, which are gas-rich planets with massive H-He envelopes \citep[e.g.][]{2018MNRAS.479.4786V, 2019ApJ...875...29M, 2022Sci...377.1211L}. Studies on the radius valley suggest the existence of atmospheric mass-loss mechanisms \citep[e.g.][]{10.1093/mnras/stab2897, 2024A&A...685A..22M, 2024NatAs...8..463B} that limit planet formation or survival in this region of the parameter space. 

The radius valley could be related to a population of initially volatile-rich planets that form beyond the ice line, then lose their outer H-He envelopes, and subsequently migrate inwards. One of the proposed mechanisms for mass loss is photoevaporation, whereby X-ray and UV radiation heats the upper atmosphere of planets during their formation process \citep{2011A&A...532A...6S, 2020A&A...643L...1V}. This effect then drives hydrodynamic outflows and results in the removal of lighter elements, especially for smaller planets \citep{2017ApJ...847...29O}. A second mechanism is core-powered mass loss, whereby a planet’s internal heat drives atmospheric escape in thin envelopes over longer timescales \citep{2018MNRAS.476..759G, 2019MNRAS.487...24G, 2020A&A...643L...1V}. A third explanation is the collision of smaller planets with planetesimals during later stages of planet formation, which erodes their atmospheres \citep{2020MNRAS.491..782W}. The centre of the radius valley increases with stellar mass and decreases with orbital period \citep[e.g.][]{2018AJ....156..264F, 2020AJ....159..211C, 2023MNRAS.519.4056H, 2024A&A...682A..66B}. For stars below 0.4\,M$_{\odot}$, the radius valley appears to be diluted since lower-mass water worlds can be much closer to the host star, and they can fill the valley. \citet{2024A&A...686L...9V} found that if the equilibrium temperature of such a water-world planet exceeds 400\,K, its radius can be inflated by up to 30\% and 15\% for planets of 1 and 5\,M$_{\oplus}$, respectively, due to the presence of water steam in their volatile layers. In order to increase the statistical evidence of the presence of the radius valley, especially for low-mass stars, more such small and close-in planets need to be characterised, and their masses need to be measured.

In this study, we focus on the M2 dwarf TOI-2285 located at a distance of 42\,pc, a thin disc star of intermediate age \citep{2022PASJ...74L...1F} hosting two transiting planet candidates with orbital periods of 9.67\,d and 13.64\,d as found by \citet{Fukui_2025}. The authors derived radii of 1.37\,R$_{\oplus}$ and 1.77\,R$_{\oplus}$, respectively, thus opening the possibility to investigate the radius valley region for low-mass stars. Although a two-planet solution is now favoured, the TESS automatic pipeline only detected TOI-2285\,b, which was validated as a confirmed planet with a period of 27.27\,d by \citet{2022PASJ...74L...1F}, with an orbital distance close to the inner edge of the habitable zone of the system. The validation article employed a limited number of moderate-precision RV measurements to rule out an astrophysical false positive, but these were too few and too uncertain to place a meaningful limit on the planetary mass. Using the incorrect period of 27.3\,d, \citet{2025A&A...696A..94D} applied a machine learning approach and found an Earth-like composition for 91\% of their models. \citet{2025AJ....170...29M} calculated a mass of $4.10^{-1.48}_{+2.91}$\,M$_{\oplus}$ and assessed a climate model for the planet suggesting a steamy atmosphere. 

We present a large number of high-precision CARMENES \citep[Calar Alto high-Resolution search for M dwarfs with Exoearths with Near-infrared and optical Échelle Spectrographs][]{2014SPIE.9147E..1FQ} RV measurements with the together with contemporaneous photometric monitoring by the Telescopi Joan Or\'o. We performed a reanalysis of the system, considered the existence of two planets, and attempted to measure or place constraints on the planetary masses and densities. We provide an overview of the most relevant properties of the star TOI-2285 in Sect.\,\ref{sec:star} and of the observations used in this study in Sect.\,\ref{sec:obs}. We describe the analysis of the individual datasets and the joint fit in Sect.\,\ref{sec:ana}. In Sect.\,\ref{sec:res}, we discuss the implications of our model for the planetary system, and finally we provide our conclusions in Sect.\,\ref{sec:con}.

\section{Host star TOI-2285} \label{sec:star}

\begin{table}                                                                   
\caption{Basic properties of the star TOI-2285.} 
\label{tab:star}                
\centering                      
\renewcommand{\arraystretch}{1.1}
\begin{tabular}{l c l}
\hline\hline
\noalign{\smallskip}
Parameter & Value & Ref.$^{a}$ \\
\noalign{\smallskip}
\hline 
\multicolumn{3}{c}{\em Identifiers} \\
TOI     & 2285              & Fu22 \\
TIC     & 329148988         & St17 \\
2MASS   & J22101513+5842221 & Sk06 \\
UCAC4   & 744-073158        & Za13 \\
Karmn   & J22102+587        & Ca16 \\
\noalign{\smallskip} 
\multicolumn{3}{c}{\em Astrometry} \\
$\alpha_{\rm J2000}$  & $22^h\,10^m\,15.141^s\pm0.014^s$ & Ga22 \\
$\delta_{\rm J2000}$  & $+58^{\circ}\,42\arcmin\,22.260\arcsec\pm0.013\arcsec$ & Ga22 \\
$\mu_{\alpha} \cos{\delta}$ [mas\,yr$^{-1}$] & $+21.234 \pm 0.018$ & Ga22 \\
$\mu_{\delta}$ (mas\,yr$^{-1}$) & $-20.905 \pm 0.015$ & Ga22 \\
$\pi$ (mas) & $23.539 \pm 0.015$ & Ga22 \\
$d$ (pc)              & $42.483 \pm 0.027$ & Ga22  \\
$\gamma$ (km\,s$^{-1}$) & $-24.70\pm0.47$ & Ga22 \\
\noalign{\smallskip} 
\multicolumn{3}{c}{\em Photometry} \\
\noalign{\smallskip} 
$B$ (mag)         & $14.90 \pm 0.06$     & Za13 \\ 
$g$ (mag)         & $14.154 \pm 0.030$   & Za13 \\     
$G_{BP}$ (mag)    & $13.6314 \pm 0.0031$ & Ga22 \\ 
$V$ (mag)         & $13.393 \pm 0.050$   & Za13 \\ 
$r$ (mag)         & $12.831 \pm 0.070$   & Za13 \\ 
$G$ (mag)         & $12.4223 \pm 0.0028$ & Ga22 \\ 
$i$ (mag)         & $11.714 \pm 0.020$   & Za13 \\ 
$G_{RP}$ (mag)    & $11.3272 \pm 0.0039$ & Ga22 \\ 
$T$ (mag)         & $11.3078 \pm 0.0073$ & St17 \\
$J$ (mag)         & $9.860 \pm 0.027$    & Sk06 \\
$H$ (mag)         & $9.262 \pm 0.028$    & Sk06 \\
$K_s$ (mag)       & $9.034 \pm 0.022$    & Sk06 \\
$W1$ (mag)        & $8.918 \pm 0.023$    & Cu13 \\
$W2$ (mag)        & $8.836 \pm 0.019$    & Cu13 \\
$W3$ (mag)        & $8.710 \pm 0.025$    & Cu13 \\
$W4$ (mag)        & $8.749 \pm 0.022$    & Cu13 \\
\noalign{\smallskip} 
\multicolumn{3}{c}{\em Astrophysical parameters} \\
\noalign{\smallskip} 
Spectral type           & M2.0$\pm$1.0\,V         & This work \\
$L_{\star}$ (L$_\odot$) & $0.03075 \pm 0.00016$   & This work \\
$T_{\rm eff}$ (K)       & $3616 \pm 92$           & This work \\
$\log{g}$ (dex)         & $5.07 \pm 0.17$         & This work \\
{[Fe/H]}                & $-0.04 \pm 0.08$        & This work \\
$R_{\star}$ (R$_\odot$) & $0.448 \pm 0.023$       & This work \\
$M_{\star}$ (M$_\odot$) & $0.448 \pm 0.026$       & This work \\
pEW (H$\alpha$) (\AA)   & $-0.28 \pm 0.33$        & This work \\
$P_{\rm rot}$ (d)       & $31.30_{-0.33}^{+0.29}$ & This work \\
HZ separation (au)      & 0.14--0.37              & This work \\
HZ period (d)           & 29--124                 & This work \\
\noalign{\smallskip}
\hline 
\end{tabular}                                                                   
\tablefoot{
$^{a}$
Fu22: \citet{2022PASJ...74L...1F};
St17: \citet{2017AJ....153..136S};
Sk06: \citet{2006AJ....131.1163S};
Za13: \citet{2013AJ....145...44Z};
Ca16: \citet{2016csss.confE.148C};
Ga22: \citet{2022A&A...667A.148G};
Cu13: \citet{2013wise.rept....1C}.
}
\end{table}     

TOI-2285 is an early M dwarf that went unnoticed for decades, appearing only in all-sky catalogues until the work by \citet{2022PASJ...74L...1F}. We summarise the most relevant identifiers, astrometry, photometry, and astrophysical parameters in Table\,\ref{tab:star}. From the integration of the optical and infrared photometry together with the latest \textit{Gaia} DR3 parallax \citep{2022A&A...667A.148G}, we determined the star's bolometric luminosity ($L_{\star}$) as \citet{2020A&A...642A.115C}. TOI~2285 shows no astrometric anomalies, RV variability, or other irregular behaviour in {\em Gaia} DR3 data that would suggest unresolved multiplicity \citep[Table 3 in][]{2025A&A...693A.228C}. Additionally, {\em Gaia} has revealed no nearby sources that could affect its photometric characterisation. We also used {\em Gaia} spectral type-absolute magnitude-colour relations \citep{2013ApJS..208....9P, 2018A&A...616A..10G} to estimate the spectral type of TOI-2285 at M2.0\,V.

In parallel, we used spectral synthesis to derive the stellar atmospheric parameters, namely, the effective temperature ($T_{\rm eff}$), surface gravity ($\log{g}$), and iron abundance ([Fe/H]), which is a proxy of stellar metallicity. In particular, we used the optical and near-infrared CARMENES template spectra \citep{2023A&A...680A..73N} after aligning and stacking the individual spectra of TOI-2285 described in Sect.\,\ref{sec:car}, the {\tt SteParSyn}\footnote{\url{https://github.com/hmtabernero/SteParSyn/}} code of \citet{2022A&A...657A..66T}, and the line list and model grid described by \citet{2021A&A...656A.162M}. For the computation, we assumed a rotational velocity ($v \sin{i}$) lower than the instrument's individual-line resolution at 2\,km\,s$^{-1}$ \citep{2018A&A...612A..49R}. The $T_{\rm eff}$ from spectral synthesis nicely matches the value expected from the estimated spectral type \citep{2020A&A...642A.115C}. With $L_{\star}$, $T_{\rm eff}$, and the Stefan-Boltzmann law, we determined the stellar radius ($R_{\star}$). Finally, we derived the stellar mass ($M_{\star}$) from $R_{\star}$ and an $M$-$R$ relation calibrated with detached eclipsing double spectroscopic binaries \citep{2019A&A...625A..68S}. All of these parameters agree within $1\sigma$ with the updated values of TOI-2285 determined by \citet{2024ApJS..271...48G}. Table\,\ref{tab:star} also shows the habitable zone (indicated as HZ) limits in orbital separation and period for the recent-Venus and early-Mars criteria defined by \cite{2013ApJ...770...82K}, the stellar rotation period ($P_{\rm rot}$) determined as described in Sect.\,\ref{pre}, and the pseudo-equivalent width (pEW) of the hydrogen Balmer H$\alpha$ line, which we measured as described by \citet{2023A&A...678A...1F}.

\citet{2024A&A...692A.206C} also measured galactocentric space velocities, $UVW$, consistent with TOI-2285 belonging to the galactic thin disc population. No membership in stellar kinematic groups has been reported. We constrained a secular acceleration smaller than 0.001\,m\,s$^{-1}$\,yr$^{-1}$, which we did not take into account in the following analyses. From $P_{\rm rot}$ and optical photometry together with the relations of \citet{2007ApJ...669.1167B, 2008ApJ...687.1264M, 2015MNRAS.450.1787A}, we estimate an age slightly younger than the Sun of $2.0^{+3.0}_{-1.0}$\,Ga, which is consistent with the kinematic classification and chromospheric activity of TOI-2285.

The only source that might contaminate the TESS light curve of TOI-2285 is a background star $\sim$4.1\,mag fainter in $G$ and located at a separation of about 13\,arcsec. \citet{2025A&A...693A.228C} did not find any common proper-motion and parallax companion to TOI-2285 within 100\,000\,au down to the \textit{Gaia} DR3 photometric limit at $G \approx$ 20.4\,mag. \citet{2024A&A...689A.302G} extended this search to a separation as large as 1\,pc ($s \lesssim$ 200\,000\,au), with negative results. At a distance of about 42\,pc, companions with spectral types L3 or later may have been missed in both searches. Besides, neither \citet{2024ApJS..271...48G} nor \citet{2025A&A...693A.228C} found any signpost of close multiplicity in the \textit{Gaia} DR3 data, down to a few tenths of an arcsecond. 

\section{Observations} \label{sec:obs}

\subsection{Doppler spectroscopy with CARMENES} \label{sec:car}

We recall that CARMENES\footnote{\url{https://carmenes.caha.es}} is a stabilised high-precision spectrometer designed to search for exoplanets around M-dwarf stars located at the Calar Alto Observatory in Almer\'ia, Spain \citep{2018SPIE10702E..0WQ, 2023A&A...670A.139R}. The instrument consists of two arms, one covering the optical (VIS, 520--960\,nm) and the other covering the near infrared (NIR, 960--1710\,nm). Observations of TOI-2285 started on 1 February 2021, upon release of the planet candidate, and measurements at a total of 113 epochs were acquired until 13 October 2022, spanning a total of 619\,d or 1.7\,years.

The CARMENES spectra were extracted with {\tt caracal} \citep{2016SPIE.9910E..0EC} and processed with {\tt serval} \citep{2018A&A...609A..12Z}, which uses a template-matching technique to produce RVs with an average internal uncertainty of 3.25\,m\,s$^{-1}$ and a standard deviation of 4.45\,m\,s$^{-1}$. The formal uncertainty was calculated from the chi-square minimization of the template match and is dominated by photon noise. The spectra were further corrected for telluric contamination using the methodology described by \citet{2023A&A...680A..73N}. For the analysis in this paper, we used the RVs and additional time series of activity indicators, such as those calculated from the H$\alpha$ $\lambda$656.279\,nm and the calcium infrared triplet Ca~{\sc ii}~IRT $\lambda$849.802, 854.209, and 866.214\,nm lines. Measurements from the cross-correlation function (CCF) as obtained with {\tt racoon} \citep{2020A&A...636A..36L} were also derived, including the full-width-at-half-maximum (FWHM) of the CCF. Other potential indicators of stellar magnetic activity extracted with {\tt serval}, {\tt racoon}, and the techniques described by \citet{2019A&A...623A..44S} were also calculated. For the RV analysis, we used the CARMENES VIS channel only. With typical signal-to-noise ratios of around 300 and photon-noise-limited RV uncertainties of $\sim$15\,m\,s$^{-1}$, the NIR RV data was excluded from our study. An overview of the temporal distribution of all datasets used in this work is given in Table\,\ref{tab:temp}, and all relevant spectral data products are provided in Table\,\ref{table:specdata}.

\subsection{Space-based transit photometry with TESS}

We used TESS photometry of TOI-2285 from sectors 16, 17, 24, 56, 57, and 84 obtained with a 2 minute cadence and from sectors 76, 77, and 83 obtained with 20 second cadence. In all cases, we used the presearch data conditioning simple aperture photometry \citep[PDCSAP;][]{2012PASP..124.1000S, 2012PASP..124..985S,2014PASP..126..100S} flux downloaded from the Mikulski Archive for Space Telescopes. The TESS observations of sectors 16, 17, and 24 were previously reported by \citet{2022PASJ...74L...1F} and the additional sectors by \citet{Fukui_2025}. In contrast to \citet{Fukui_2025}, however, we analysed the 20 second short-cadence photometry available for sectors 76, 77, and 83 instead of the 2 minute cadence data.

\subsection{Ground-based transit photometry with MuSCAT3}

In addition to the transits observed with TESS, TOI-2285 was followed-up on several occasions with the ground-based multi-band imagers MuSCAT2 and MuSCAT3 \citep{2019JATIS...5a5001N, 2020SPIE11447E..5KN}. In this study, we include publicly available MuSCAT3 observations from the 2-m Faulkes Telescope North (FTN) of Las Cumbres Observatory Global Telescope at the Haleakal{\=a} Observatory, Hawai'i, USA. Existing published observations from 6 October 2020 were obtained simultaneously in the $g'$, $r'$, $i'$, and $z_s'$ bands \citep{2022PASJ...74L...1F}. The MuSCAT2 observations were analysed by \citet{2022PASJ...74L...1F} but are not publicly available.

\subsection{Ground-based photometry with TJO}

TOI-2285 was observed with the 0.8-m Telescopi Joan Or\'o (TJO) at the Observatori del Montsec in Sant Esteve de la Sarga, Lleida, Spain, as part of a photometric monitoring campaign of TESS targets. The aim of the observations was to determine the rotation period of the star from photometric variations. To acquire the data, we used the TJO LAIA 4k$\times$4k CCD camera with a field of view of $30\arcmin \times 30\arcmin$ and a plate scale of 0.4$\arcsec$\,pixel$^{-1}$. Photometric observations were obtained using the Johnson $R$ filter and an integration time of 120\,s. Standard data reduction was performed with the \texttt{icat} pipeline \citep{2006IAUSS...6E..11C} and differential aperture photometry was calculated with \texttt{AstroImageJ} \citep{2017AJ....153...77C}. We collected a total of 700 measurements between 3 February 2021 and 9 June 2022, contemporarily to the spectroscopic observations. Data were binned nightly to obtain 126 epochs with a time baseline of $\sim 490\,$d, or 1.3\,years, which we provide in Table\,\ref{table:photdata}.

\section{Analysis} \label{sec:ana}

\subsection{Individual datasets} \label{pre}

\begin{figure*}
\centering
\includegraphics[width=\textwidth]{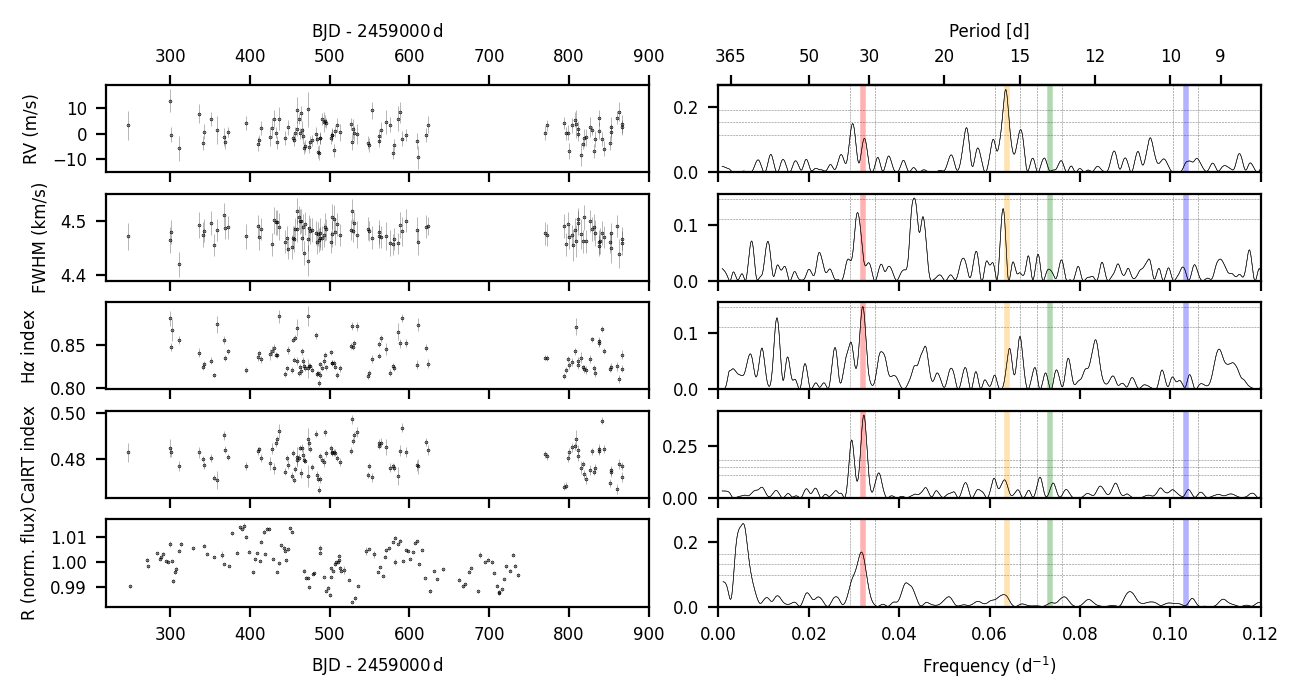}
\caption{Time series of measurements and corresponding periodograms for CARMENES RVs, various spectroscopic CARMENES activity indices (CCF FWHM and H$\alpha$ and Ca~IRT indices), and $R$-band TJO photometry, from top to bottom. Periodograms are shown in the relevant frequency range. Vertical lines indicate the stellar rotation period and the second harmonic at 31.3\,d (red) and 15.7\,d (orange), respectively, as discussed in the text, and the orbital periods of TOI-2285\,b and TOI-2285\,c at 13.6\,d (green) and 9.7\,d (blue), respectively. Vertical dashed black lines mark the aliases for all those periods, whereas the horizontal dashed black lines indicate FAP levels of 10, 1, and 0.1\% (from bottom to top).}
\label{fig:activity}
\end{figure*}

The analysis with the Generalised Lomb-Scargle periodogram \citep[GLS][]{2009A&A...496..577Z} of the CARMENES RV data shows a significant signal -- false alarm probability (FAP) $<0.1\%$ -- with a period of $P_{{\rm RV},1} = 15.74\,$d, illustrated in the top panels in Fig.\,\ref{fig:activity}. After subtracting this periodicity, another signal is visible at $P_{{\rm RV},2} = 33.79\,$d with a FAP of $\sim 1\%$.

The periodogram of the TJO photometry shows two significant signals with periods of $P_{{\rm phot},1} = 181.8\,$d (semi-amplitude $A_{{\rm R},1}$ of $4.3\cdot10^{-3}$) and $P_{{\rm phot},2} =31.5\,$d ($A_{{\rm R},2}=3.8\cdot10^{-3}$). The $P_{{\rm phot},1}$ signal is highly significant, but it is likely related to the yearly sampling frequency, and there is not sufficient information to make a solid claim about its nature. The Ca~IRT index, which is a robust tracer for stellar rotation for late-type stars \citep{2019A&A...623A..44S}, also shows a significant peak at $P_{{\rm CaIRT}} = 31.1$\,d, while the other indices depicted in Fig.\,\ref{fig:activity}, namely, CCF FWHM and H$\alpha$, show excess power around the 32- and 16-d regions. The periodograms of other potential indicators do not have any prominent signals. 

The measured pEW(H$\alpha$) value of $-0.3 \pm 0.3$ (see Table\,\ref{tab:star}) indicates a moderate activity level. We would expect the stellar rotation signal to be visible in the activity indices, as reported in this study \citep[see][]{2021A&A...652A..28L}. We attribute the lack of variability in other indices to the modest magnetic activity of the target and to its relative faintness (for CARMENES), which limited the signal-to-noise ratio of the spectra and prevented the measurement of activity indicators with sufficient precision.

From the analysis above, the most likely interpretation of the signals around 31\,d is the rotation of the star. While the first harmonic is most significant in the photometry and the activity indicators, the RV shows the most prominent signal at the second harmonic and the second most prominent signal at the yearly alias of the rotation period. We can estimate that the observed photometric modulation results from a spot filling factor of approximately 5 to 15\%. To calculate these values, we used StarSim \citep{2016A&A...586A.131H} to produce models with photometric variability of 0.4\%, as observed, and temperature differences between the photosphere and the darker spots of 100 to 1\,000\,K, following Fig.\,1 of \cite{2021ApJ...907...89H}. Assuming a stellar rotation axis inclination $i=90$\,deg (i.e. equator on), the maximum RV signal induced by rotational modulation with spot coverages of 5--15\% would have an amplitude of $RV_{\rm max} \sim 2.5$ to 3.5\,m\,s$^{-1}$. The RV signal amplitudes that we measure at 15.7 and 33.8\,d are 2.8 and 2.0\,m~s$^{-1}$, respectively, which when combined produce a modulation with an amplitude of $\sim 3-4$\,m\,s$^{-1}$, fully consistent with the StarSim-generated models matching the photometric observations. 

\subsection{Joint RV and photometry analysis}\label{sec:joint}

We performed a joint analysis of the TOI-2285 system by combining TESS photometry, ground-based follow-up photometry from MuSCAT3, and RV measurements from CARMENES. The modelling was carried out using the COde for exoplaNet ANalysis (\CONAN; \citealt{Lendl2017}; \citealt{Akinsanmi2025}). We note that \CONAN simultaneously models transit light curves and RVs with Markov chain Monte Carlo (MCMC) sampling. In the analysis we fitted the following parameters: stellar density ($\rho_\star$), orbital period ($\it{P_\mathrm{orb}}$), mid-transit time ($T_0$), planet-to-star radius ratio ($R_{P}/R_{\star}$), impact parameter ($b$), eccentricity ($e$), argument of periastron ($\omega_{\star}$), and RV semi-amplitude ($K$). We derived quadratic limb-darkening coefficients ($q_{1}$, $q_{2}$) and their associated uncertainties for various photometric filters (TESS $T$ and MuSCAT3 $g'r'i'z_s$) using the \texttt{LDCU} code \citep{Deline2022}, fitting them with Gaussian priors. 

The TESS data were de-trended using Gaussian processes (GPs) with an approximate Mat\'ern-3/2 kernel \citep{Foreman:2017} to account for systematics, while the multi-band MuSCAT3 transits for one night were de-trended using linear models in FWHM and airmass following \citet{2022PASJ...74L...1F}. We adopted zero jitter due to adopting a GP model. The resulting best fits are consistent with \citet{Fukui_2025}. The priors of the parameters and the posterior estimates are listed in Table~\ref{tab:posteriors}. 

The RV jitter induced by stellar activity was treated as correlated noise using a GP approach. That is, the covariance matrix of the observations included in the likelihood function of the RV observations was parametrised by the quasi-periodic and cosine kernel \citep[QPC;][]{2021A&A...645A..58P}. This kernel considers four hyperparameters that are related to stellar variability from rotational modulation: the period $P_{\mathrm{GP}}$, the timescale of covariance decay $\alpha_{\mathrm{CARM}}\ (= 2\lambda_{\mathrm{CARM}}^{-2}$, where $\lambda_{\mathrm{CARM}}$ is the average spot lifetime), the covariance amplitude $h_{\mathrm{CARM}}$ of the first harmonic (parameter $h_{1,{\mathrm{CARM}}} = \sqrt{h_{\mathrm{CARM}}^2 - h_{2,{\mathrm{CARM}}}^2}$ is fitted), and the amplitude of the second harmonic $h_{2,{\mathrm{CARM}}}$. We fit an offset $\gamma_{\mathrm{CARM}}$ and a jitter value $\sigma_{w,\mathrm{CARM}}$ on the CARMENES RVs, the latter providing an adjustment of the instrumental measurement uncertainties arising from systematic errors or from limitations of the model. We distributed the priors for the rotation period around 33\,d (in accordance with the signal in the RV data) and the spot lifetime from 15 to 800\,d, as suggested in \cite{2021A&A...645A..58P}.

Since the derived upper limits for the RV semi-amplitudes are well below the level of the correlated noise attributed to stellar activity, we evaluated the robustness of the GP approach on the RVs and whether it  partially absorbs the planetary signal. To do so, we introduced synthetic Keplerian signals using the derived parameters for planets b and c and added semi-amplitudes into the existing CARMENES RVs in order to reach their reported 3$\sigma$ upper limits For the test, we fitted RV offset and jitter and applied the same priors for all parameters as in the joint fit (see Table\,\ref{tab:posteriors}). As visible in Table\,\ref{tab:synK}, we were then able to recover the planetary parameters including the introduced semi-amplitudes. As a sanity check, we also report on the test results of different injected amplitudes for both planets. The results of these injection-recovery tests are strong signs for the validity of our GP approach.

\begin{table}                                                                   
\caption{Injection-recovery tests for planets b and c.}                  
\label{tab:synK}                                                                        
\centering      
\renewcommand{\arraystretch}{1.2}
\begin{tabular}{l l l l }
\hline \hline
\noalign{\smallskip}
Parameter & Injected Value & Recovered Value  \\
\noalign{\smallskip}
\hline
\noalign{\smallskip}
$K_{\rm b}$ [m\,s$^{-1}$] & $1.6 = 0.47 + 1.13$ & $1.55^{+0.42}_{-0.43}$ (0.20--2.93) \\
$K_{\rm c}$ [m\,s$^{-1}$] & $2.0 = 0.82 + 1.18$ & $1.96^{+0.43}_{-0.40}$ (0.82--3.29) \\
\noalign{\smallskip}
\hline
\noalign{\smallskip}
$K_{\rm b,test}$ [m\,s$^{-1}$] & $1.0 = 0.47 + 0.53$ & $0.97^{+0.40}_{-0.40}$ (0.01--2.34) \\
$K_{\rm c,test}$ [m\,s$^{-1}$] & $2.5 = 0.82 + 1.68$ & $2.46^{+0.44}_{-0.41}$ (1.25--3.78) \\
\noalign{\smallskip}
\hline 
\end{tabular}   
\tablefoot{The upper part reports on the injection and recovery of planets, with their reported upper limits on the semi-amplitudes as in Table\,\ref{tab:posteriors}. The lower part reports on planets with semi-amplitudes 1 and 2.5\,m\,s$^{-1}$  as a sanity check. For the recovered semi-amplitudes, 3$\sigma$ ranges are reported in parenthesis.}
\end{table}     

We fit eccentricities of $0.10^{+0.16}_{-0.07}$ and $0.14^{+0.14}_{-0.10}$ for TOI-2285\,b and c, respectively. To evaluate whether the improvement in the RV fit could be attributed to chance under the assumption of a circular orbit, we applied the Lucy-Sweeney test \citep{LucySweeney}. This test adopts a 5\% significance threshold, requiring $e > 2.45\times\sigma_{\mathrm{e}}$ for the eccentricity to be considered significant ($\sigma_{\mathrm{e}}$ is the eccentricity uncertainty). Neither planet met this criterion, indicating that the detected eccentricities are not statistically significant. The corresponding $3\sigma$ upper limits of the eccentricities for the fit including free $e$ would be 0.64 for TOI-2285\,b and 0.72 for TOI-2285\,c, respectively. We further used the critical angular momentum deficit criterion by \citep{2017A&A...607A..35P} on all the posteriors of this test to get further constraints on the eccentricities based on the stability of the system. As a result, we obtained $3\sigma$ upper limits of 0.64 for TOI-2285\,b and 0.68 for TOI-2285\,c, slightly changing the results. The corresponding semi-amplitudes as reported in the table, are consistent with the ones for fixed eccentricities. Considering these unconstrained values, we fixed the eccentricity and argument of periastron to zero in the final analysis (Sect.\,\ref{sec:dynanalysis}). We recognize that the circularity of the orbit is still a strong assumption and that it is not a clear implication resulting from the statistical insignificance of the derived eccentricities. We also evaluated the importance of the uniform priors on the semi-amplitude K by performing the joint fit with loguniform priors ranging from 0.01 to 5. We thereby reached values of K=0.12 and $0.42\,m\,s^{-1}$ for TOI-2285\,b and c, respectively, with 3$\sigma$ upper limits of 1.3 and $1.8\,m\,s^{-1}$. Since our aim was to obtain the upper mass limits of the planets, we report the values of the more conservative approach with 1.6 and 2.0\,m$\,s^{-1}$.

\begin{figure*}
   \centering
   \includegraphics[width=\hsize]{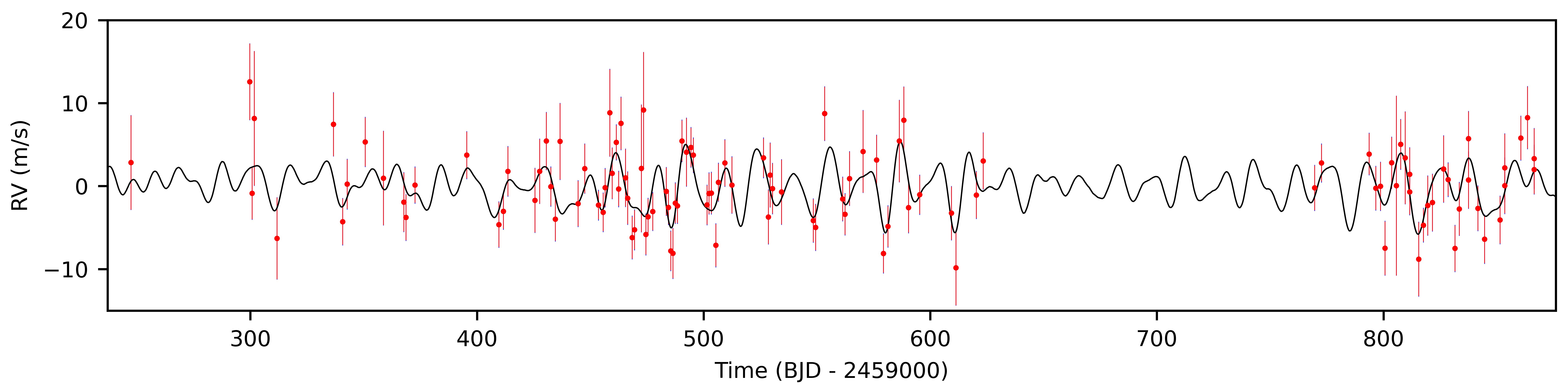}
      \caption{RV measurements (red) together with the joint optimal fit of the two Keplerian functions at 9.7 and 13.6\,days together with a GP (in black) using a QPC kernel constrained to the rotation period ($P=31.3$\,days) found from the activity indices and photometry. A jitter value of 0.36\,m\,s$^{-1}$, as resulting from the fit, was added in quadrature to the measurement uncertainties (3.3\,m\,s$^{-1}$ on average) of the observations.}
   \label{fig:rvfit}
   \end{figure*}

\begin{figure}
   \centering
   \includegraphics[width=\hsize]{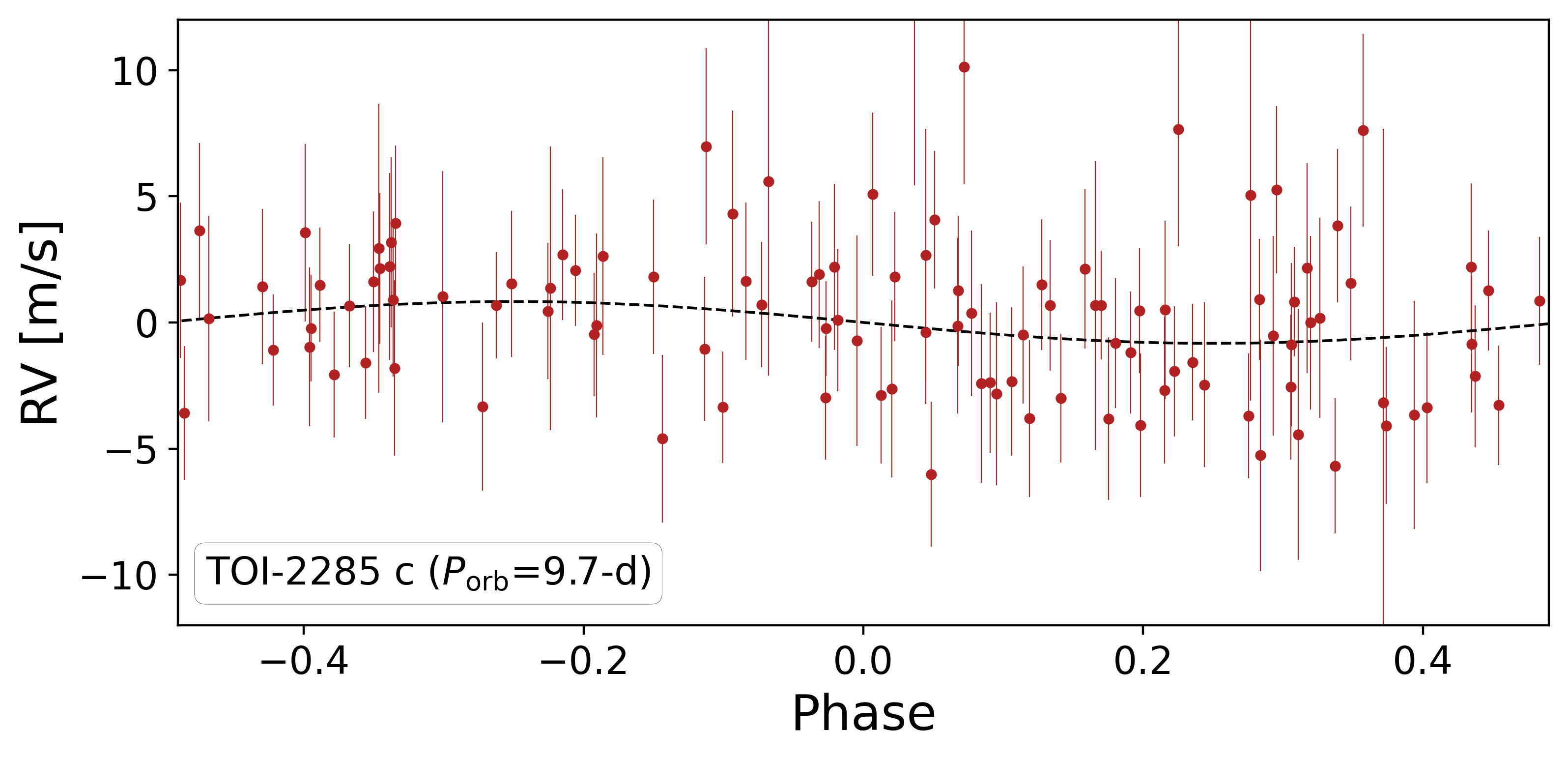}
   \includegraphics[width=\hsize]{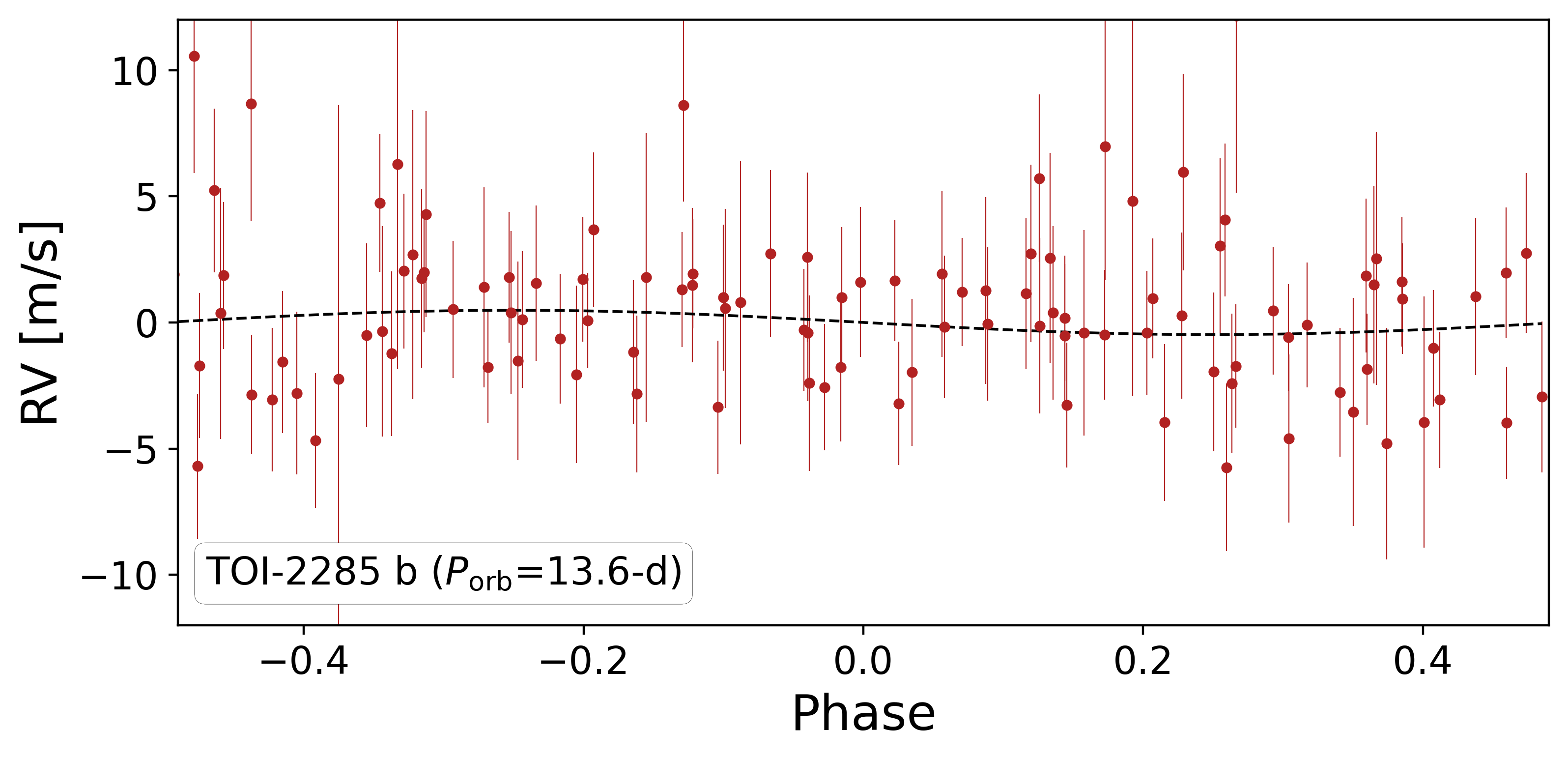}
      \caption{\textit{Top}: RV data (in red) phase-folded to TOI-2285\,c's orbital period ($P_{\rm orb}=9.67$\,d, $K=0.82$\,m\,s$^{-1}$). The contributions from TOI-2285\,c and from stellar activity as fitted with the GP have been removed. The black curve shows the planetary orbit. \textit{Bottom}: Same but for TOI-2285\,b ($P_{\rm orb}=13.64$\,d, $K=0.47$\,m\,s$^{-1}$).}
   \label{fig:rvphase}
   \end{figure}

\begin{figure}
   \centering
   \includegraphics[width=6cm]{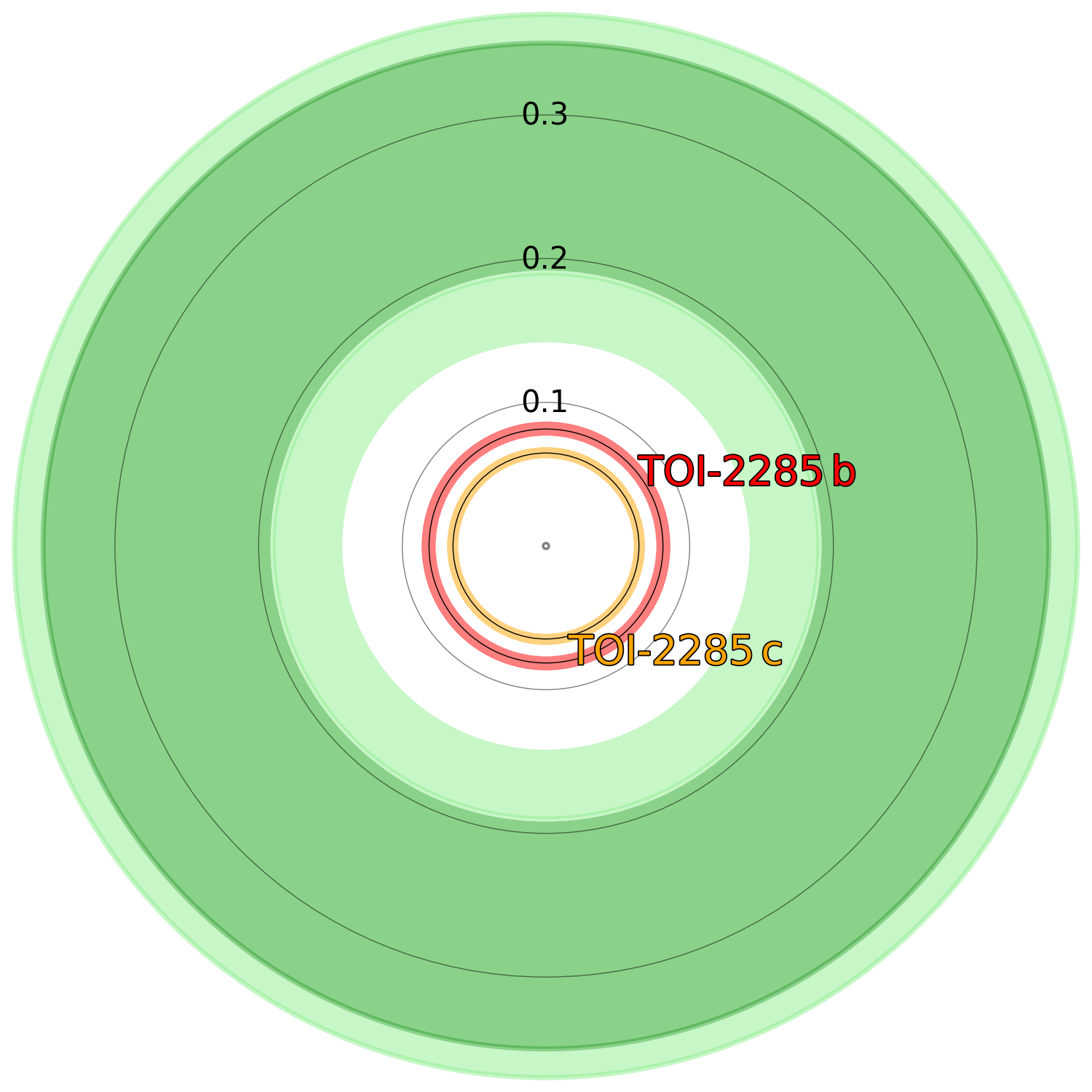}      
   \caption{Orbital plot for TOI-2285\,b (red) and c (orange) including 1$\sigma$ uncertainties. The dark green region shows the recent Venus and early Mars limits of the habitable zone given by \citet{2013ApJ...770...82K}, from 0.14 to 0.37\,au. The light green region shows the limits 0.19 and 0.35\,au according to the runaway greenhouse and the maximum greenhouse effect.}
         \label{fig:arch}
   \end{figure}

The best fit to the RV data is shown in Fig.\,\ref{fig:rvfit}, and the phase-folded curves of the orbits of TOI-2285\,b and c are shown in Fig.\,\ref{fig:rvphase}. A scheme of the orbital architecture is given in Fig.\,\ref{fig:arch}. The results are discussed in the next section.

\section{Discussion}\label{sec:res}

\subsection{Planetary parameters}

We calculated additional planet parameters for the TOI-2285 system and show them in Table\,\ref{tab:planetaryparams}. We confirm the orbital periods of TOI-2285\,b and c at 13.64 and 9.67\,d, respectively, placing both planets interior to the inner edge of the habitable zone. We reproduced the planetary radii of 1.72 and 1.47\,R$_{\oplus}$ and other orbital parameters, within 3$\sigma$ from the values of \citet{Fukui_2025}. In our final results, the Doppler signals of the orbits do not have sufficient statistical significance to reach the detection threshold. That is, the distribution of MCMC posterior samples is consistent with zero within 3$\sigma$ for both RV semi-amplitudes. We calculated the orbital semi-major axes of 0.081 and 0.065\,au, equilibrium temperatures (with null Bond albedo) of 399\,K and 447\,K, and instellations of 4.7 and 7.4\,S$_{\oplus}$, respectively, for TOI-2285\,b and c. Despite not having a detection, we were able to place upper limits on the masses of the planets (the inclinations of both orbits are close to 90\,deg) and their densities. With 99.7\% confidence, we determine that the masses and densities of TOI-2285\,b and c must be below 3.3 and 3.8\,M$_{\oplus}$ and $3.8$\,g\,cm$^{-3}$ and $9.3$\,g\,cm$^{-3}$, respectively. 

\begin{table}[]
\caption{Derived parameters for TOI-2285\,b and TOI-2285\,c.}
\centering
\renewcommand{\arraystretch}{1.2}
\begin{center}
\begin{tabular}{lcc}
\hline\hline
\noalign{\smallskip} 
Fitted parameters & TOI-2285\,b & TOI-2285\,c \\
\noalign{\smallskip} 
\hline
\noalign{\smallskip} 
    $P_{\rm orb}$ [d]                       & 13.635227$^{+0.000038}_{-0.000035}$ & 9.673215$^{+0.000038}_{-0.000034}$\\
\noalign{\smallskip} 
    $R_{\rm p}$ [R$_{\oplus}$]              & $1.716^{+0.094}_{-0.094}$           & $1.47^{+0.14}_{-0.14}$\\
\noalign{\smallskip} 
    $M_{\rm p}$ [M$_{\oplus}$]$^{(a)}$      & $0.93^{+0.71}_{-0.56}$ ($<$3.3)     & $1.43^{+0.73}_{-0.65}$ ($<$3.8)  \\
\noalign{\smallskip} 
    $\rho_{\rm p}$ [g\,cm$^{-3}$]$^{(a)}$   & $1.09^{+0.83}_{-0.65}$ ($<$3.8)     & $2.66^{+1.60}_{-1.20}$ ($<$9.3)  \\
\noalign{\smallskip} 
    $i$ [deg]                               & $89.73^{+0.16}_{-0.18}$             & $88.387^{+0.084}_{-0.093}$\\
\noalign{\smallskip} 
    $b$                                     & $0.18^{+0.12}_{-0.11}$              & $0.877^{+0.033}_{-0.038}$\\
    $a/R_\star$                             & $39.2^{+1.0}_{-1.3}$                & $31.2^{+0.8}_{-1.0}$\\
\noalign{\smallskip} 
    $a$ [au]                                & $0.0814^{+0.0049}_{-0.0048}$        & $0.0647^{+0.0039}_{-0.0038}$\\
\noalign{\smallskip} 
    $T_{14}$ [h]                            & $2.70^{+0.04}_{-0.05}$              & $1.29^{+0.12}_{-0.13}$ \\
\noalign{\smallskip} 
    $T_{\rm eq}$ [K] $^{(b)}$               & $399 \pm 11$                        & $447 \pm 12$  \\
\noalign{\smallskip} 
    $S_{\rm p}$ [S$_\oplus$]$^{(c)}$        & $4.66^{+0.56}_{-0.55}$              & $7.38^{+0.89}_{-0.87}$  \\

\noalign{\smallskip} 
\hline 
\end{tabular}
\tablefoot{$^{(a)}$ For the planetary masses and densities, we show the formal results derived from the fitted semi-amplitude $K$ and the 3$\sigma$ upper limits. $^{(b)}$ $T_{\rm eq}$ was calculated assuming a Bond albedo of $A_{\rm Bond} = 0$, different from the assumption of \citet{Fukui_2025}. $^{(c)}$ Instellation was calculated using $S_{\rm p} = L_{\star} / (4\pi\textit{a}^{2})$.
}
\label{tab:planetaryparams}
\end{center}
\end{table}

\subsection{Dynamical analysis}\label{sec:dynanalysis}

\begin{figure}[h]
  \centering
  \includegraphics[width=0.48\textwidth]{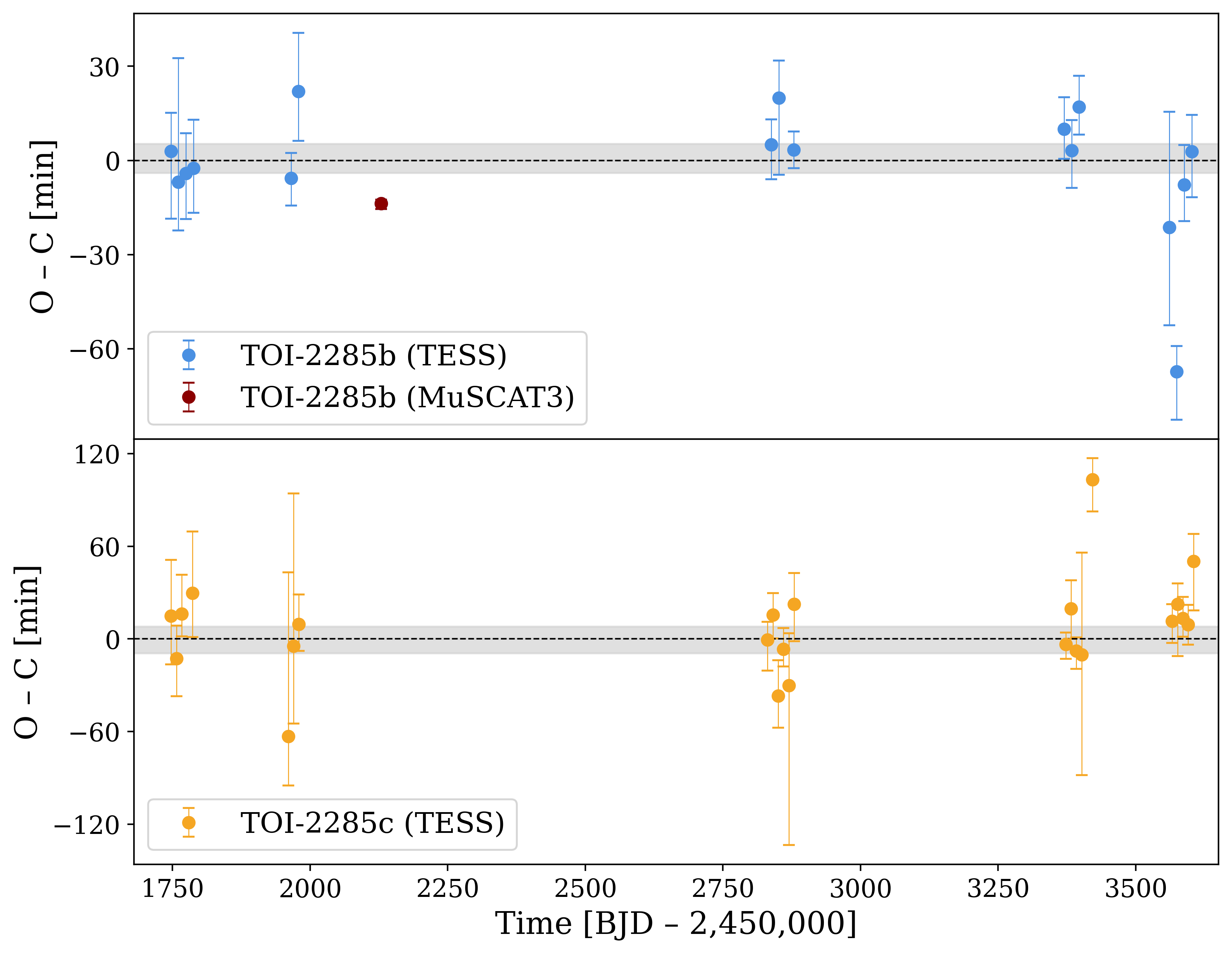}
  \caption{Transit times for each transit of TOI-2285\,b (\textit{top}) and TOI-2285\,c (\textit{bottom}) obtained from the TESS and MuSCAT3 photometry, as indicated. The grey regions represent the 1$\sigma$ uncertainties of the inner and outer planet ephemeris reported in Table \ref{tab:posteriors}.}
  \label{fig:ttv} 
\end{figure}

Given that the orbital period ratio of the two planets in the system is close to 7:5 (i.e. $P_\mathrm{b} / P_\mathrm{c} \approx 1.409$), this commensurability could be indicative of a near-resonant configuration. We therefore performed a transit-time variation (TTV) analysis to investigate potential dynamical interactions, set upper mass limits to the transiting planets, and searched for additional non-transiting companions. To characterise these variations, we used \texttt{CONAN} to first derive individual transit mid-times by fitting each transit separately using all available photometric data. Each timing point corresponds either to a TESS sector or to the MuSCAT3 multi-band transit. The resulting $O-C$ diagram is shown in Fig.\,\ref{fig:ttv}. The detected TTVs were compared for consistency with the parameters derived in Sect.\,\ref{sec:joint}. 

We also investigated whether additional constraints for the planetary masses could be obtained from the TTVs. Although the results presented in Sect.\,\ref{sec:joint} are consistent with zero eccentricity, small eccentricities might have an impact on the TTVs. We therefore ran a model with eccentricity as a free parameter, using $\sqrt{e}\sin\omega$ and $\sqrt{e}\cos\omega$ as parameters. Drawing from those posteriors, we used {\tt TTVFaster} \citep{ttvfaster} to check whether the observed TTV amplitudes are consistent with the planetary parameters. We also fitted the observed transit times using {\tt TTVFaster} in order to obtain independent mass estimates from the TTVs. The TTVs are indeed consistent with the planetary parameters. Additional constraints on the planetary masses, however, could not be derived because of the small TTV amplitudes. A more elaborate photodynamical modelling jointly with the RVs was therefore deemed unnecessary.

We checked the temporal evolution of the resonant angles because the period ratio is close to 7:5. In general, the resonant argument in the near-coplanar case has the following form:
\begin{equation}
    \label{eq:resonance:twobody:general}
    \varphi = j_1 \lambda' + j_2 \lambda +j_3 \varpi' + j_4 \varpi +j_5\Omega' + j_6 \Omega,
\end{equation}
\noindent with $\sum_{i=1}^6 j = 0$ from the d'Alembert relation \citep{MurrayDermott_SolSysDyn}. The parameters $\lambda$, $\varpi$, and $\Omega$ represent the mean longitude, the longitude of periapsis, and the longitude of the ascending node, respectively. For planets showing a period commensurability of the form
\begin{equation}
    \frac{n}{n'} = \frac{p+q}{q}, \label{eq:resonance:twobody:coeffs}\\
\end{equation}
\noindent the second-order resonance arguments led to the largest perturbations in the near-coplanar case:
\begin{align}
    \varphi &= (p+q)\lambda' - q\lambda - 2\varpi' {\rm\,\,\, or} \\
    \varphi &= (p+q)\lambda' - q\lambda - 2\varpi {\rm\,\,\, or} \\
    \varphi &= (p+q)\lambda' - q\lambda - \varpi' - \varpi 
    \label{eq:resonance:twobody:angle}
\end{align}
\noindent \citep{MurrayDermott_SolSysDyn}.
A mean motion resonance would require $\Dot{\varphi}$=d$\varphi$/dt to be close to zero. Drawing 100 parameters from the posteriors including non-zero eccentricities, all solutions showed continuous temporal evolution of $\varphi$. Hence the system is not in a second-order mean motion resonance. For this analysis we used {\tt rebound} \citep{rebound}, integrating the system for 1\,000 orbits of the inner planet with an integration step of 5\% of the inner orbit using the {\tt WHFast} integrator \citep{wh,reboundwhfast}.

The small mutual perturbations evident from the low-amplitude TTVs already indicate long-term dynamical stability of the planetary system. Nevertheless, we tested the stability using different criteria. We used the angular momentum deficit \citep[][]{1997A&A...317L..75L} and the mean exponential growth of nearby orbits (MEGNO) implemented in {\tt rebound} \citep{rebound,reboundvar}. The system was again integrated with the {\tt WHFast} \citep{wh,reboundwhfast} integrator for 10\,000 orbits of the inner planet, using 5\% of the inner orbit as the integration step size. We found no indication of instability for any of the parameter combinations from the posteriors.

\subsection{Planetary composition}

\begin{figure*}
   \centering
   \includegraphics[width=\hsize]{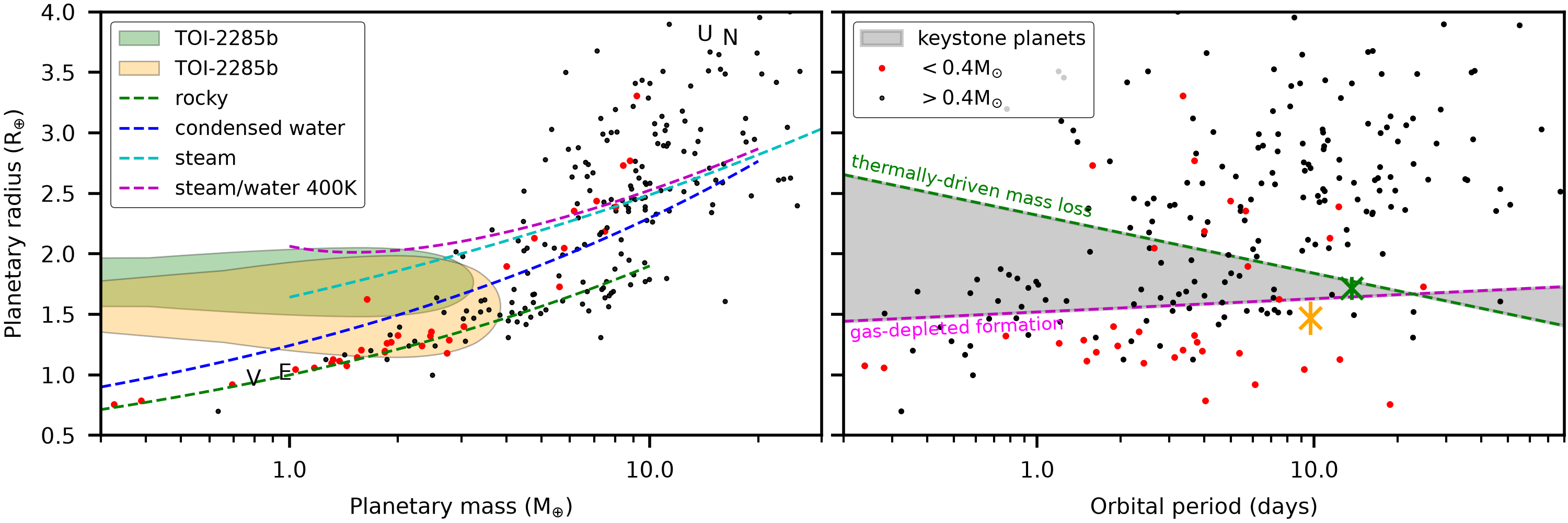}      
   \caption{{\it Left:} Mass-radius diagram of known planets from the NASA Expolanet Archive with radii measured to $<$8\% and masses to $<$20\% precision (black dots for host stars $>$0.4\,M$_{\odot}$; red dots for $<$0.4\,M$_{\odot}$). TOI-2285\,b (green) and c (orange) are shown with their 99.7\% (3$\sigma$) confidence intervals. The 3$\sigma$ limits are compatible with zero, and our study therefore reports upper mass limits of <3.3 and <3.8\,M$_{\oplus}$ for TOI-2285\,b and c, respectively. Solar System planets (V, E, U, N) are labelled. Composition models include Earth-like ($<$5\% water, green dashed), water-rich with 45–50\% water at $T_{\rm eq} <$ 400\,K (blue) and $>$ 400\,K (cyan) \citep{2020A&A...643L...1V}, and a 50\% water steam plus 50\% Earth-like model at 400\,K (magenta; \citealt{2021ApJ...914...84A}) in the ranges where they are defined. {\it Right:} Planetary radius vs orbital period for the same planets as on the left plot. The green dashed line indicates the lower limit for thermally driven mass-loss mechanisms, whereas the magenta dashed line indicates the upper limit for a gas-depleted formation. The grey filled area is the location of the so-called keystone planets \citep{2020AJ....159..211C}.}
         \label{fig:histo}
   \end{figure*}

TOI-2285\,b and c are located near the centre and at the inner edge of the radius valley, with radii of 1.72 and 1.47\,R$_{\oplus}$, respectively. We compare the planetary radii and masses with models and literature data in Fig.\,\ref{fig:histo}. 

The density of TOI-2285\,b, with a $3\sigma$ upper limit of 3.8\,g\,cm$^{-3}$, is significantly lower than the Earth's value of 5.51\,g\,cm$^{-3}$. This is a consequence of its radius, which appears to be inflated by about 30\% \citet{2024A&A...686L...9V} with respect to the expected model value ($\sim$1.2\,R$_{\oplus}$). We can most certainly exclude an Earth-like composition for this planet and assume a water fraction $>$45\%. Following the inflated radius hypothesis and considering also the equilibrium temperature above 400\,K, the water should be in form of steam in the volatile layers, which would also agree with the results from \citet{2025AJ....170...29M}. The planet can therefore be regarded as a possibly inflated sub-Neptune or a water world. It is located in a hitherto unpopulated region of the mass-radius diagram, thus adding to the low number of water worlds around M-dwarf stars \citep[e.g.][]{2021A&A...645A..41L, 2023AJ....165..167C, 2024ApJ...960L...3C, 2024MNRAS.52711138O}. 

TOI-2285\,c has a high instellation and consequently a high equilibrium temperature. The values for the mass upper limit and the radius of the planet suggest condensed water in its outer layers and that it likely underwent a gas-depleted formation process. The planet could be both a hot rocky planet or an unusually low-mass sub-Neptune. Close to the position of TOI-2285\,c in the left panel of Fig.\,\ref{fig:histo} is the planet L\,98-59\,d, which has similar physical properties. A mass of $1.64 \pm 0.07$\,M$_{\oplus}$, a radius of $1.627 \pm 0.041$\,R$_{\oplus}$, and an equilibrium temperature of $416 \pm 9$\,K. L\,98-59\,d were detected by TESS. The planet is part of a five-planet system, and its properties were most recently measured using NIRISS and NIRSpec (on board JWST) and ESPRESSO and HARPS data by \citet{2025AJ....170..154C}. The authors found the planet to be most likely a water world with a water-mass fraction of 0.16. Similar to L\,98-59\,d and e, and possibly also L\,98-59\,c and f, TOI-2285\,c is located in the region of composition degeneracy of H$_2$ and H$_2$O. 

\subsection{Magnetic dark spots on the host star}

The GP fit to the RV data yielded a stellar rotation period of $P_{\rm rot} = 31.30^{+0.29}_{-0.33}$\,d and an average decay time for the data correlation (covariance at zero time-lag, or spot lifetime) of $\lambda_{\rm CARM} = 104^{+61}_{-43}$\,d. Although somewhat unconstrained, $\lambda$ is about 3.3 times $P_{\rm rot}$. The RV amplitude of the activity modulation signal is $2.94$\,m\,s$^{-1}$, which is in agreement with our earlier estimates based on synthetic models and the photometric observations (see Sect.\,\ref{pre}). When comparing the two individual amplitudes $h$ and $h_2$ of the QPC kernel, we were able to compare the spot coverage between the more and the less spotted stellar hemispheres through the relation ${F}_{\rm low}/{F}_{\rm high} = h_2 / h$. The resulting value of $57 \pm 26$\% indicates a rather homogeneous and random spot distribution on the stellar surface but with a slight overdensity around two stable active longitudes \citep{2021A&A...645A..58P}. Absolute spot filling factors as estimated from the {\tt StarSim} code and the $4.3\cdot10^{-3}$ photometric modulation range from 5 to 15\%, depending on the assumed temperature contrast. The low value of the additional jitter of $0.32$\,m\,s$^{-1}$ reflects the quality of our model and the resulting fit. 

\section{Conclusions}\label{sec:con}

In the present study, we analysed 113 high-resolution CARMENES spectra, nine sectors of space-based TESS photometry, one transit from the ground-based multi-band MuSCAT3 instrument, and 126 nights of low-cadence ground-based follow-up TJO/LAIA photometry of the star TOI-2285. The analysis of the individual datasets revealed that the target is a moderately active M2-type star with a rotation period of 31.3\,days. We find the star to be covered with dark active regions with a filling factor of 5 to 15\%, resulting in a photometric variability of $\sim4\cdot10^{-3}$ and an RV semi-amplitude of about 2.5--3.5\,m\,s$^{-1}$. The spots have an average lifetime of three to four rotation cycles, and the more and the less spot-covered hemispheres show a coverage ratio of 60\%. This may indicate a quite homogeneous distribution perhaps divided into two active longitudes, which would also explain the prevalence of the second harmonic in the periodograms.

The joint fit of the data confirms and refines previously published \citep{Fukui_2025} stellar and planetary parameters of the two-planet system around TOI-2285. Both planets have orbital inclinations close to 90\,deg and are closer to the star than the inner edge of the habitable zone. The analysis of the RV data did not yield significant detections of the Doppler signals of the transiting planets. We applied several tests to ensure that our results are compatible with a dynamically stable system. We further find that the system is not in a second-order mean-motion resonance, but we did not find evidence of non-zero eccentricity with e$<0.64$ and e$< 0.68$ at 3$\sigma$ for TOI-2285\,b and c, respectively.

Regarding the planet's properties, TOI-2285\,b, which has an orbital period of 13.64\,d, could be an inflated sub-Neptune of 1.72\,R$_{\oplus}$, receiving five times Earth's insolation. We were able to determine a $3\sigma$ upper limit to the density, with $\rho_{\rm b} <3.8$\,g\,cm$^{-3}$, which places it below Earth's value. We can exclude a rocky nature for this planet, and we can assume a water mass $>$45\%. In line with the inflated radius hypothesis, the hot water in the volatile layers of its atmosphere should be in steam form. A precise mass measurement of this target could support more detailed study of the radius valley for M-dwarf host stars. We also studied TOI-2285\,c, which has a planetary orbital period of 9.67\,d. Given the mass upper limit and its radius, the planet is compatible with being terrestrial and also having an unusually low-mass sub-Neptune, with a likely presence of condensed hot water in the outer volatile layers. We assumed that the planet, with its $3\sigma$ upper mass limit of 3.8\,M$_{\oplus}$, is a water steam world rather than an H-He-rich sub-Neptune. The planet receives seven times Earth's insolation on its surface.

The two sub-Neptunes orbiting this main-sequence M star offer the opportunity for follow-up observations. Additional RV measurements are still needed to detect the planets with sufficient statistical significance and therefore determine precise masses. With their RV amplitudes being  below 1\,m\,s$^{-1}$, we estimate that we would need to double the number of CARMENES observations to cross the detection threshold. Other high-resolution spectrographs in the northern hemisphere, such as MAROON-X and HARPS-N, could be of help in achieving this goal. Both planets add to the small number of objects that can be used to explore the radius valley in M dwarfs and have the additional advantage of their host star having a moderate activity level. Both planets likely have an atmosphere mostly composed of water. TOI-2285\,b, with its low irradiance, its inflated radius, its particular location in the mass-radius diagram, and its keystone nature according to the radius-orbital period diagram, is certainly an interesting target for further atmospheric characterisation with JWST. 

\begin{acknowledgements}

CARMENES is an instrument at the Centro Astron\'omico Hispano en Andaluc\'ia (CAHA) at Calar Alto (Almer\'{\i}a, Spain), operated jointly by the Junta de Andaluc\'ia and the Instituto de Astrof\'isica de Andaluc\'ia (CSIC).     
Funding for CARMENES has been provided by the 
  Max-Planck-Institut f\"ur Astronomie (MPIA), 
  Consejo Superior de Investigaciones Cient\'{\i}ficas (CSIC),
  European Regional Development Fund (ERDF), 
  Ministerio de Ciencia, Innovaci\'on y Universidades (MICIU),
  Deutsche Forschungsgemeinschaft (DFG)
  and the members of the CARMENES Consortium.

The Telescopi Joan Or\'o (TJO) of the Montsec Observatory (OdM) is owned by the Generalitat de Catalunya and operated by the Institute for Space Studies of Catalonia (IEEC).

We acknowledge financial support from the Agencia Estatal de Investigaci\'on (AEI/10.13039/501100011033) of the MICIU and the ERDF ``A way of making Europe'' through projects 
  PID2023-150491NB-I00,   
  PID2023-150468NB-I00,  
  PID2022-137241NB-C4[1:4],     
  PID2021-125627OB-C3[1:2],     
  PID2020-120375GB-I00,   
  the internal project 2023AT003 associated to RYC2021-031640-I, 

  the Consolidaci\'on Investigadora programme CNS2022-136050,
and the Centre of Excellence ``Severo Ochoa'' and ``Mar\'ia de Maeztu'' awards to the Instituto de Astrof\'isica de Andaluc\'ia (CEX2021-001131-S) and Institut de Ci\`encies de l'Espai (CEX2020-001058-M).

This work was also funded by the
Centres de Recerca de Catalunya (CERCA) programme,
the Suport a Grups de Recerca (SGR) 01526/2021, 
and by the European Research Council (ERC) under the European Union’s Horizon Europe programme (ERC Advanced Grant SPOTLESS no. 101140786 and ERC Starting Grant THIRSTEE, no. 101164189).

Views and opinions expressed are, however, those of the author(s) only and do not necessarily reflect those of the European Union or the European Research Council. Neither the European Union nor the granting authority can be held responsible for them.

\end{acknowledgements}

\bibliographystyle{aa}
\bibliography{biblio.bib} 

\onecolumn

\begin{appendix}

\section{Data tables}

\begin{table}[h!]                                                               
\caption{Observation times of the different datasets used in this work.}                        
\label{tab:temp}                                                                        
\centering      
\renewcommand{\arraystretch}{1.1}
\begin{tabular}{l l l l}
\hline \hline
\noalign{\smallskip}
Dataset & Start and end dates & BJD & Band or \\ 
  &  & [d] & wavelength range$^{a}$ \\ 
\noalign{\smallskip}
\hline
\noalign{\smallskip}
TESS S16 & 11 Sep 2019 -- 07 Oct 2019 & 2458738 -- 2458764 & $T$ \\
TESS S17 & 07 Oct 2019 -- 02 Nov 2019 & 2458764 -- 2458790 & $T$\\
TESS S24 & 16 Apr 2020 -- 13 May 2020 & 2458956 -- 2458983 & $T$\\
MuSCAT3  & 06 Oct 2020 -- 07 Oct 2020 & 2459129 -- 2459130 & $g',~r',~i',~z_{s}$\\
CARMENES & 01 Feb 2021 -- 13 Oct 2022 & 2459247 -- 2459866 & VIS, NIR \\
TJO      & 03 Feb 2021 -- 09 Jun 2022 & 2459249 -- 2459740 & $R$\\
TESS S56 & 01 Sep 2022 -- 30 Sep 2022 & 2459824 -- 2459853 & $T$\\
TESS S57 & 30 Sep 2022 -- 29 Oct 2022 & 2459853 -- 2459882 & $T$\\
TESS S76 & 26 Feb 2024 -- 26 Mar 2024 & 2460367 -- 2460396 & $T$\\
TESS S77 & 26 Mar 2024 -- 23 Apr 2024 & 2460396 -- 2460424 & $T$\\
TESS S83 & 05 Sep 2024 -- 01 Oct 2024 & 2460559 -- 2460585 & $T$\\
TESS S84 & 01 Oct 2024 -- 26 Oct 2024 & 2460585 -- 2460610 & $T$\\
\noalign{\smallskip}
\hline 
\end{tabular}   
\tablefoot{
$^{a}$
TESS $T$ filter is 0.6--1.0\,$\mu$m \citep{2015JATIS...1a4003R};
MuSCAT3 are Sloan $g'$, $r'$, and $i'$, and short $z_s$;
CARMENES VIS and NIR cover 520--960\,nm ($\mathcal{R} \approx$ 94\,600) and 960--1710\,nm ($\mathcal{R} \approx$ 80\,400), respectively;
TJO $R$ is Johnson.
}
\end{table}

\begin{table}[htb]
\caption{Median values and 68$\%$ confidence intervals of the posterior distributions from the joint modelling.}
\centering
\renewcommand{\arraystretch}{1.13}
\setlength{\tabcolsep}{35pt}
\begin{center}
\begin{tabular}{lcc}
\hline\hline
\noalign{\smallskip} 
Parameter & Prior$^{(a)}$ & Posterior$^{(b)}$ \\
\noalign{\smallskip} 
\hline
    \multicolumn{3}{c}{\it Stellar fit parameters} \\
    $\rho_\star$ [g\,cm$^{-3}$]   &  $\mathcal{N}(7.02, 1.15)$ &  $6.11^{+0.50}_{-0.57}$ \\
    
    \multicolumn{3}{c}{\it Fit parameters for TOI-2285\,b}  \\
    
    $\it{P_\mathrm{orb}}$ [d]  & $\mathcal{N}(13.635, 0.1)$   & $13.635227^{+0.000038}_{-0.000035}$ \\
    $T_0$ [BJD -- 2458000]     & $\mathcal{N}(747.1831, 0.1)$ & $747.1707^{+0.0014}_{-0.0018}$ \\
    $R_{P}/R_{\star}$          & $\mathcal{U}(0.01, 0.05)$    & $0.03514^{+0.00067}_{-0.00070}$ \\
    $\textit{b}$               & $\mathcal{U}(0, 1.2)$        & $0.18^{+0.12}_{-0.11}$ \\
    $\textit{e}^{(c)}$               & $\mathcal{F}(0)$             & 0 (adopted, 3$\sigma<0.64$)\\
    $K$ [m\,s$^{-1}$]$^{(d)}$  & $\mathcal{U}(0, 5)$          & $0.47^{+0.34}_{-0.28}$ ($<$1.6) \\
    
    \multicolumn{3}{c}{\it Fit parameters for TOI-2285\,c}   \\
    
    $\it{P_\mathrm{orb}}$ [d] & $\mathcal{N}(9.673, 0.1)$    & $9.673215^{+0.000038}_{-0.000034}$ \\
    $T_0$ [BJD -- 2458000]    & $\mathcal{N}(747.6202, 0.1)$ & $747.6337^{+0.0045}_{-0.0044}$ \\
    $R_{P}/R_{\star}$         & $\mathcal{U}(0.01, 0.05)$    & $0.0300^{+0.0025}_{-0.0024}$ \\
    $\textit{b}$              & $\mathcal{U}(0, 1.2)$        & $0.877^{+0.033}_{-0.038}$ \\
    $\textit{e}^{(c)}$              & $\mathcal{F}(0) $            & 0 (adopted, 3$\sigma<0.68$)  \\
    $K$ [m\,s$^{-1}$]$^{(d)}$ & $\mathcal{U}(0, 5)$          & $0.82^{+0.38}_{-0.36}$ ($<$2.0)\\
    
    \multicolumn{3}{c}{\it GP parameters}   \\
    
    $h_{1, \mathrm{CARM}}$ [m\,s$^{-1}$], first GP amplitude  & $\mathcal{U}(0, 10)$   & $2.42^{+0.64}_{-0.59}$ \\
    $h_{2, \mathrm{CARM}}$ [m\,s$^{-1}$], second GP amplitude & $\mathcal{U}(0, 10)$   & $1.67^{+0.71}_{-0.70}$  \\
    $h_{\mathrm{CARM}}$ [m\,s$^{-1}$], full GP amplitude      & ...                    & $2.94^{+0.56}_{-0.55}$  \\
    $P_{\rm GP}$ [d], rotation period                         & $\mathcal{N}(33,2)$    & $31.30^{+0.29}_{-0.33}$ \\
    $\lambda_{\mathrm{CARM}}$ [d], GP length scale            & $\mathcal{U}(15, 800)$ & $104^{+61}_{-43}$  \\
    $\log{\sigma_{\mathrm{GP,TESS}}}$ [ppm], GP amplitude     & $\mathcal{N}(0, 1000)$ & $468^{+26}_{-24}$ \\
    $\log{\rho_{\mathrm{GP,TESS}}}$ [d], GP length scale      & $\mathcal{N}(0, 10)$   & 0.743$^{+0.063}_{-0.059}$ \\
    
    \multicolumn{3}{c}{\it Instrumental parameters}   \\
    
    $\gamma_{\mathrm{CARM}}$ [$\mathrm{m\,s^{-1}}$]   & $\mathcal{N}(0, 30)$ & $0.02^{+0.27}_{-0.28}$ \\
    $\sigma_{w,\mathrm{CARM}}$ [$\mathrm{m\,s^{-1}}$] & $\mathcal{U}(0, 30)$ & $0.36^{+0.36}_{-0.25}$ \\
    $\log{\sigma_{w,\mathrm{TESS}}}$                  & $\mathcal{F}(0)$     & 0 (adopted) \\
    $\log{\sigma_{w,\mathrm{MuSCAT3}}}$               & $\mathcal{F}(0)$     & 0 (adopted) \\
    
    \multicolumn{3}{c}{\it Limb darkening parameters}   \\ 
    
    $q_{1,\mathrm{TESS}}$        & $\mathcal{N}(0.245,0.018)$ & $0.246^{+0.019}_{-0.020}$ \\
    $q_{2,\mathrm{TESS}}$        & $\mathcal{N}(0.293,0.016)$ & $0.293^{+0.017}_{-0.017}$ \\
    $q_{1,\mathrm{MuSCAT3},g'}$  & $\mathcal{N}(0.558,0.049)$& $0.588^{+0.049}_{-0.050}$ \\
    $q_{2,\mathrm{MuSCAT3},g'}$  & $\mathcal{N}(0.336,0.021)$ & $0.332^{+0.020}_{-0.021}$ \\
    $q_{1,\mathrm{MuSCAT3},i'}$  & $\mathcal{N}(0.284,0.028)$ & $0.284^{+0.028}_{-0.028}$ \\
    $q_{2,\mathrm{MuSCAT3},i'}$  & $\mathcal{N}(0.301,0.021)$ & $0.301^{+0.021}_{-0.022}$ \\
    $q_{1,\mathrm{MuSCAT3},r'}$  & $\mathcal{N}(0.529,0.069)$ & $0.546^{+0.079}_{-0.077}$ \\
    $q_{2,\mathrm{MuSCAT3},r'}$  & $\mathcal{N}(0.315,0.030)$ & $0.314^{+0.035}_{-0.034}$ \\
    $q_{1,\mathrm{MuSCAT3},zs}$  & $\mathcal{N}(0.179,0.016)$ & $0.178^{+0.014}_{-0.015}$ \\
    $q_{2,\mathrm{MuSCAT3},zs}$  & $\mathcal{N}(0.283,0.018)$ & $0.285^{+0.016}_{-0.016}$ \\

\hline 
\end{tabular}
\tablefoot{$^{(a)}$For the priors, $\mathcal{N}(\mu, \sigma^{2})$ indicates a normal distribution with mean $\mu$ and variance $\sigma^{2}$, $\mathcal{U}(a, b)$ a uniform distribution between $a$ and $b$, log$\mathcal{U}(a, b)$ a log-uniform distribution between $a$ and $b$, and $\mathcal{F}(a)$ a parameter fixed to value $a$.  
$^{(b)}$The posterior estimate indicates the median value and error bars for the 68\% credibility intervals. 
$^{(c)}$ We provide the 3$\sigma$ upper limits of the eccentricities for the fits with free eccentricities and after the angular momentum deficit stability criterion by \citep{2017A&A...607A..35P}. For the test, semi-amplitiudes of K$=0.50^{+0.36}_{-0.29}$\,m\,s$^{-1}$ with $3\sigma$ limits of 1.6\,m\,s$^{-1}$ were calculated for TOI-2285\,b and  K$=0.75^{+0.37}_{-0.37}$\,m\,s$^{-1}$ (1.9\,m\,s$^{-1}$) for TOI-2285\,c.
$^{(d)}$ We provide the formal results of the fit and the 3$\sigma$ upper limits for the semi-amplitudes of the signals. 
}
\label{tab:posteriors}
\end{center}
\end{table}

\setlength{\LTcapwidth}{\textwidth}
\onecolumn
\begin{longtable}{l rr rr rr rr}
\caption{TOI-2285 CARMENES spectroscopic data products.} \label{table:specdata}\\
\hline\hline
\noalign{\smallskip} 
BJD & RV & dRV & H$\alpha$ & dH$\alpha$ & CaIRT & dCaIRT & FWHM & dFWHM \\ 
(d) & (m\,s$^{-1}$) & (m\,s$^{-1}$) & & & & & (km\,s$^{-1}$) & (km\,s$^{-1}$) \\
\noalign{\smallskip} 
\hline
\noalign{\smallskip} 
\endfirsthead

\multicolumn{9}{c}%
{{\tablename\ \thetable.{} Continued.}} \\
\hline\hline
\noalign{\smallskip} 
BJD & RV & dRV & H$\alpha$ & dH$\alpha$ & CaIRT & dCaIRT & FWHM & dFWHM \\
(d) & (m\,s$^{-1}$) & (m\,s$^{-1}$) & & & & & (km\,s$^{-1}$) & (km\,s$^{-1}$) \\
\noalign{\smallskip} 
\hline
\noalign{\smallskip} 
\endhead

\hline
\endfoot

\hline
\endlastfoot

2459247.2877 & +2.799 & 5.672 & 0.9384 & 0.0105 & 0.4828 & 0.0042 & 4.471 & 0.024 \\
2459299.7010 & +12.531 & 4.579 & 0.8802 & 0.0082 & 0.4847 & 0.0038 & 4.464 & 0.024 \\
2459300.7011 & $-$0.904 & 3.120 & 0.8470 & 0.0045 & 0.4830 & 0.0021 & 4.479 & 0.022 \\
2459301.6815 & +8.118 & 8.086 & 0.8670 & 0.0123 & 0.4837 & 0.0060 & 4.401 & 0.020 \\
2459311.6853 & $-$6.342 & 4.916 & 0.8552 & 0.0049 & 0.4769 & 0.0021 & 4.420 & 0.023 \\
2459336.6109 & +7.393 & 3.805 & 0.8407 & 0.0054 & 0.4828 & 0.0024 & 4.492 & 0.024 \\
2459340.6548 & $-$4.323 & 2.767 & 0.8243 & 0.0034 & 0.4799 & 0.0015 & 4.474 & 0.023 \\
2459342.6484 & +0.191 & 2.969 & 0.8276 & 0.0034 & 0.4772 & 0.0015 & 4.482 & 0.021 \\
2459350.6505 & +5.278 & 2.929 & 0.8314 & 0.0039 & 0.4804 & 0.0017 & 4.496 & 0.022 \\
2459358.6479 & +0.920 & 5.659 & 0.8732 & 0.0097 & 0.4706 & 0.0041 & 4.483 & 0.020 \\
2459367.6403 & $-$1.979 & 3.543 & 0.8549 & 0.0046 & 0.4902 & 0.0020 & 4.512 & 0.021 \\
2459368.6350 & $-$3.817 & 2.731 & 0.8342 & 0.0033 & 0.4840 & 0.0015 & 4.487 & 0.020 \\
2459372.6323 & +0.087 & 2.128 & 0.8423 & 0.0028 & 0.4809 & 0.0013 & 4.488 & 0.022 \\
2459395.4321 & +3.690 & 2.805 & 0.8211 & 0.0034 & 0.4768 & 0.0016 & 4.471 & 0.023 \\
2459409.6407 & $-$4.677 & 2.698 & 0.8355 & 0.0038 & 0.4833 & 0.0017 & 4.491 & 0.020 \\
2459411.6432 & $-$3.091 & 2.086 & 0.8400 & 0.0028 & 0.4841 & 0.0013 & 4.470 & 0.024 \\
2459413.6343 & +1.732 & 2.953 & 0.8330 & 0.0037 & 0.4804 & 0.0017 & 4.485 & 0.021 \\
2459425.5716 & $-$1.763 & 3.851 & 0.8390 & 0.0062 & 0.4780 & 0.0027 & 4.482 & 0.029 \\
2459427.5909 & +1.738 & 3.866 & 0.8427 & 0.0054 & 0.4845 & 0.0023 & 4.457 & 0.022 \\
2459430.5708 & +5.386 & 3.430 & 0.8457 & 0.0055 & 0.4758 & 0.0026 & 4.501 & 0.025 \\
2459432.5677 & $-$0.098 & 2.306 & 0.8386 & 0.0032 & 0.4868 & 0.0015 & 4.497 & 0.023 \\
2459434.5540 & $-$4.033 & 2.583 & 0.8380 & 0.0029 & 0.4886 & 0.0013 & 4.497 & 0.023 \\
2459436.6076 & +5.337 & 4.577 & 0.8824 & 0.0071 & 0.4922 & 0.0032 & 4.489 & 0.025 \\
2459444.5348 & $-$2.151 & 2.734 & 0.8162 & 0.0034 & 0.4744 & 0.0015 & 4.461 & 0.021 \\
2459447.4734 & +2.068 & 2.942 & 0.8441 & 0.0045 & 0.4774 & 0.0020 & 4.448 & 0.019 \\
2459453.5198 & $-$2.330 & 1.711 & 0.8554 & 0.0029 & 0.4826 & 0.0013 & 4.469 & 0.021 \\
2459455.6269 & $-$3.190 & 2.276 & 0.8326 & 0.0030 & 0.4707 & 0.0014 & 4.466 & 0.023 \\
2459456.5158 & $-$0.235 & 2.265 & 0.8582 & 0.0031 & 0.4755 & 0.0014 & 4.484 & 0.021 \\
2459458.5632 & +8.791 & 5.236 & 0.8697 & 0.0098 & 0.4808 & 0.0043 & 4.518 & 0.024 \\
2459459.6218 & +1.501 & 3.043 & 0.8313 & 0.0049 & 0.4796 & 0.0021 & 4.486 & 0.024 \\
2459461.4602 & +5.229 & 2.048 & 0.8169 & 0.0029 & 0.4805 & 0.0013 & 4.506 & 0.022 \\
2459462.4780 & $-$0.386 & 2.069 & 0.8249 & 0.0027 & 0.4849 & 0.0013 & 4.499 & 0.022 \\
2459463.5148 & +7.511 & 3.138 & 0.8194 & 0.0047 & 0.4736 & 0.0022 & 4.499 & 0.023 \\
2459465.5357 & +0.948 & 3.447 & 0.8422 & 0.0039 & 0.4846 & 0.0018 & 4.469 & 0.024 \\
2459466.4092 & $-$1.488 & 3.133 & 0.8314 & 0.0047 & 0.4819 & 0.0020 & 4.489 & 0.023 \\
2459468.4270 & $-$6.237 & 2.524 & 0.8251 & 0.0035 & 0.4796 & 0.0016 & 4.441 & 0.022 \\
2459469.4656 & $-$5.304 & 2.364 & 0.8230 & 0.0028 & 0.4792 & 0.0013 & 4.495 & 0.021 \\
2459472.4690 & +2.094 & 7.658 & 0.8829 & 0.0111 & 0.4886 & 0.0047 & 4.427 & 0.029 \\
2459473.4781 & +9.127 & 6.962 & 0.8228 & 0.0108 & 0.4723 & 0.0047 & 4.467 & 0.022 \\
2459474.4893 & $-$5.864 & 2.421 & 0.8254 & 0.0031 & 0.4869 & 0.0014 & 4.487 & 0.023 \\
2459475.3994 & $-$3.735 & 2.166 & 0.8258 & 0.0030 & 0.4842 & 0.0013 & 4.481 & 0.023 \\
2459477.5176 & $-$3.109 & 2.228 & 0.8213 & 0.0028 & 0.4765 & 0.0013 & 4.484 & 0.022 \\
2459483.4514 & $-$0.678 & 2.856 & 0.8606 & 0.0038 & 0.4910 & 0.0017 & 4.478 & 0.022 \\
2459484.4402 & $-$2.608 & 1.998 & 0.8166 & 0.0034 & 0.4731 & 0.0016 & 4.461 & 0.022 \\
2459485.4603 & $-$7.843 & 2.341 & 0.8176 & 0.0027 & 0.4712 & 0.0012 & 4.476 & 0.022 \\
2459486.4137 & $-$8.136 & 2.998 & 0.8065 & 0.0035 & 0.4665 & 0.0015 & 4.465 & 0.022 \\
2459487.4707 & $-$2.096 & 2.401 & 0.8155 & 0.0037 & 0.4710 & 0.0016 & 4.478 & 0.026 \\
2459488.3890 & $-$2.422 & 2.053 & 0.8274 & 0.0028 & 0.4813 & 0.0013 & 4.468 & 0.021 \\
2459490.3918 & +5.407 & 2.465 & 0.8235 & 0.0031 & 0.4796 & 0.0014 & 4.468 & 0.022 \\
2459492.4267 & +4.048 & 4.090 & 0.8312 & 0.0047 & 0.4784 & 0.0020 & 4.475 & 0.022 \\
2459494.3782 & +4.625 & 2.344 & 0.8384 & 0.0031 & 0.4915 & 0.0014 & 4.488 & 0.026 \\
2459495.4494 & +3.690 & 2.017 & 0.8238 & 0.0029 & 0.4823 & 0.0014 & 4.484 & 0.019 \\
2459501.4388 & $-$2.310 & 2.343 & 0.8411 & 0.0031 & 0.4845 & 0.0014 & 4.461 & 0.020 \\
2459502.3620 & $-$0.928 & 2.436 & 0.8291 & 0.0028 & 0.4823 & 0.0013 & 4.475 & 0.024 \\
2459503.3782 & $-$0.885 & 2.466 & 0.8285 & 0.0034 & 0.4831 & 0.0015 & 4.508 & 0.023 \\
2459505.4067 & $-$7.173 & 2.552 & 0.8293 & 0.0033 & 0.4828 & 0.0015 & 4.504 & 0.025 \\
2459506.4655 & +0.418 & 2.237 & 0.8248 & 0.0029 & 0.4827 & 0.0014 & 4.480 & 0.024 \\
2459509.3844 & +2.743 & 2.778 & 0.8156 & 0.0034 & 0.4803 & 0.0015 & 4.493 & 0.020 \\
2459512.4704 & +0.091 & 3.378 & 0.8229 & 0.0040 & 0.4786 & 0.0018 & 4.473 & 0.020 \\
2459526.3490 & +3.362 & 2.345 & 0.8485 & 0.0038 & 0.4836 & 0.0017 & 4.483 & 0.019 \\
2459528.5303 & $-$3.757 & 3.237 & 0.8716 & 0.0048 & 0.4972 & 0.0020 & 4.518 & 0.021 \\
2459529.3621 & +1.297 & 3.833 & 0.8475 & 0.0031 & 0.4878 & 0.0014 & 4.482 & 0.021 \\
2459530.3507 & $-$0.339 & 3.011 & 0.8522 & 0.0033 & 0.4902 & 0.0015 & 4.496 & 0.020 \\
2459534.3214 & $-$0.752 & 3.885 & 0.8710 & 0.0052 & 0.4916 & 0.0023 & 4.475 & 0.024 \\
2459548.3288 & $-$4.189 & 2.579 & 0.8134 & 0.0030 & 0.4730 & 0.0014 & 4.485 & 0.021 \\
2459549.4119 & $-$5.024 & 2.738 & 0.8175 & 0.0030 & 0.4767 & 0.0014 & 4.481 & 0.019 \\
2459553.3681 & +8.693 & 3.219 & 0.8330 & 0.0046 & 0.4719 & 0.0021 & 4.469 & 0.022 \\
2459561.2889 & $-$1.586 & 2.598 & 0.8375 & 0.0029 & 0.4854 & 0.0013 & 4.471 & 0.021 \\
2459562.3337 & $-$3.443 & 2.448 & 0.8507 & 0.0037 & 0.4870 & 0.0017 & 4.480 & 0.022 \\
2459564.3857 & +0.871 & 3.211 & 0.8571 & 0.0046 & 0.4870 & 0.0020 & 4.470 & 0.020 \\
2459570.2890 & +4.124 & 4.941 & 0.8450 & 0.0072 & 0.4852 & 0.0035 & 4.473 & 0.026 \\
2459576.2937 & +3.113 & 2.959 & 0.8179 & 0.0043 & 0.4761 & 0.0020 & 4.459 & 0.024 \\
2459579.2683 & $-$8.154 & 2.310 & 0.8261 & 0.0031 & 0.4769 & 0.0015 & 4.457 & 0.019 \\
2459581.2737 & $-$4.902 & 2.446 & 0.8234 & 0.0034 & 0.4761 & 0.0016 & 4.467 & 0.019 \\
2459586.2929 & +5.385 & 4.914 & 0.8647 & 0.0096 & 0.4723 & 0.0040 & 4.459 & 0.020 \\
2459588.2974 & +7.902 & 4.004 & 0.8515 & 0.0053 & 0.4834 & 0.0024 & 4.492 & 0.024 \\
2459590.3504 & $-$2.630 & 3.000 & 0.8804 & 0.0045 & 0.4935 & 0.0020 & 4.480 & 0.026 \\
2459595.3224 & $-$1.079 & 2.312 & 0.8522 & 0.0046 & 0.4830 & 0.0020 & 4.500 & 0.021 \\
2459609.2972 & $-$3.305 & 3.192 & 0.8270 & 0.0053 & 0.4771 & 0.0023 & 4.483 & 0.023 \\
2459611.2937 & $-$9.876 & 4.518 & 0.8729 & 0.0077 & 0.4768 & 0.0033 & 4.462 & 0.024 \\
2459620.3041 & $-$1.111 & 2.802 & 0.8465 & 0.0041 & 0.4872 & 0.0018 & 4.489 & 0.021 \\
2459623.3055 & +2.994 & 3.371 & 0.8281 & 0.0051 & 0.4837 & 0.0021 & 4.491 & 0.016 \\
2459769.6071 & $-$0.255 & 2.676 & 0.8352 & 0.0033 & 0.4820 & 0.0015 & 4.477 & 0.021 \\
2459772.6389 & +2.744 & 2.238 & 0.8347 & 0.0032 & 0.4810 & 0.0014 & 4.474 & 0.020 \\
2459793.6338 & +3.822 & 2.465 & 0.8145 & 0.0034 & 0.4678 & 0.0015 & 4.490 & 0.022 \\
2459796.5459 & $-$0.297 & 2.595 & 0.8212 & 0.0035 & 0.4682 & 0.0016 & 4.457 & 0.021 \\
2459798.6715 & $-$0.068 & 2.881 & 0.8335 & 0.0039 & 0.4805 & 0.0018 & 4.493 & 0.023 \\
2459800.6256 & $-$7.522 & 3.224 & 0.8261 & 0.0040 & 0.4831 & 0.0018 & 4.470 & 0.022 \\
2459803.5460 & +2.778 & 3.064 & 0.8300 & 0.0045 & 0.4851 & 0.0020 & 4.473 & 0.019 \\
2459805.6081 & +0.009 & 10.813 & 0.8408 & 0.0128 & 0.4853 & 0.0058 & 4.455 & 0.028 \\
2459807.5308 & +4.988 & 2.975 & 0.8421 & 0.0037 & 0.4857 & 0.0017 & 4.483 & 0.022 \\
2459809.5242 & +3.368 & 5.557 & 0.8706 & 0.0098 & 0.4887 & 0.0039 & 4.463 & 0.029 \\
2459811.4885 & +1.379 & 3.192 & 0.8261 & 0.0041 & 0.4812 & 0.0019 & 4.504 & 0.020 \\
2459811.5100 & $-$0.755 & 2.705 & 0.8317 & 0.0040 & 0.4839 & 0.0019 & 4.496 & 0.022 \\
2459815.4971 & $-$8.840 & 4.447 & 0.8350 & 0.0064 & 0.4762 & 0.0030 & 4.475 & 0.028 \\
2459817.5418 & $-$4.751 & 1.959 & 0.8238 & 0.0029 & 0.4775 & 0.0013 & 4.462 & 0.021 \\
2459819.5161 & $-$2.382 & 3.561 & 0.8225 & 0.0045 & 0.4733 & 0.0020 & 4.506 & 0.022 \\
2459821.5580 & $-$2.030 & 3.417 & 0.8205 & 0.0045 & 0.4710 & 0.0021 & 4.463 & 0.021 \\
2459826.5087 & +2.020 & 3.990 & 0.8336 & 0.0049 & 0.4752 & 0.0022 & 4.500 & 0.020 \\
2459828.4970 & +0.737 & 1.962 & 0.8560 & 0.0032 & 0.4833 & 0.0014 & 4.485 & 0.022 \\
2459831.5019 & $-$7.552 & 2.757 & 0.8233 & 0.0034 & 0.4743 & 0.0016 & 4.489 & 0.024 \\
2459833.3916 & $-$2.792 & 3.164 & 0.8171 & 0.0046 & 0.4758 & 0.0020 & 4.478 & 0.024 \\
2459837.4436 & +5.671 & 3.267 & 0.8537 & 0.0050 & 0.4843 & 0.0022 & 4.454 & 0.019 \\
2459837.4644 & +0.694 & 3.387 & 0.8516 & 0.0045 & 0.4835 & 0.0020 & 4.462 & 0.022 \\
2459841.5852 & $-$2.718 & 2.657 & 0.8683 & 0.0034 & 0.4967 & 0.0016 & 4.477 & 0.022 \\
2459844.6040 & $-$6.435 & 2.888 & 0.8430 & 0.0036 & 0.4844 & 0.0017 & 4.470 & 0.021 \\
2459851.4080 & $-$4.122 & 2.833 & 0.8222 & 0.0041 & 0.4693 & 0.0018 & 4.460 & 0.020 \\
2459853.4484 & +2.164 & 4.080 & 0.9663 & 0.0013 & 0.4749 & 0.0019 & 4.449 & 0.026 \\
2459853.4730 & +0.017 & 3.344 & 0.8243 & 0.0044 & 0.4740 & 0.0019 & 4.477 & 0.019 \\
2459860.5464 & +5.741 & 2.610 & 0.8251 & 0.0048 & 0.4668 & 0.0022 & 4.490 & 0.020 \\
2459863.5103 & +8.205 & 3.732 & 0.8102 & 0.0044 & 0.4778 & 0.0021 & 4.440 & 0.027 \\
2459866.4526 & +3.275 & 3.614 & 0.8387 & 0.0048 & 0.4721 & 0.0022 & 4.460 & 0.022 \\
2459866.4754 & +1.960 & 2.931 & 0.8225 & 0.0037 & 0.4770 & 0.0017 & 4.467 & 0.021 \\
\noalign{\smallskip}
\hline                                          
\end{longtable}

\begin{table}   
\centering  
\caption{TOI-2285 TJO photometric data in the $R$ band.}                                
\label{table:photdata}        
\begin{tabular}{l rr | l rr | l rr}   
\hline\hline 
\noalign{\smallskip}
BJD & Flux & dFlux & BJD & Flux & dFlux & BJD & Flux & dFlux \\
(d) & (ppm) & (ppm) & (d) & (ppm) & (ppm) & (d) & (ppm) & (ppm) \\
\noalign{\smallskip}
\hline                                          
\noalign{\smallskip}
2459249.2807 & $-$9.709 & 0.578 & 2459436.3570 & $-$0.622 & 0.665 & 2459570.2396 & +4.509 & 0.593 \\
2459271.2854 & +0.787 & 0.859 & 2459439.3945 & +6.560 & 0.558 & 2459574.2496 & +5.248 & 0.434 \\
2459271.7236 & $-$1.742 & 0.638 & 2459442.6443 & +5.568 & 0.509 & 2459579.2408 & +7.749 & 0.474 \\
2459278.7067 & +1.663 & 1.519 & 2459443.6581 & +4.254 & 0.486 & 2459581.4555 & $-$0.014 & 1.112 \\
2459283.7027 & +3.433 & 0.498 & 2459444.6623 & +0.550 & 0.485 & 2459582.3449 & +9.518 & 0.619 \\
2459286.6357 & +1.206 & 0.616 & 2459447.3360 & +4.976 & 0.568 & 2459585.3913 & +6.957 & 0.257 \\
2459288.6856 & +1.858 & 0.322 & 2459450.3324 & +13.206 & 0.613 & 2459588.2487 & +8.306 & 0.604 \\
2459290.6973 & +3.178 & 0.493 & 2459453.3302 & +11.942 & 0.677 & 2459592.2554 & +0.202 & 0.392 \\
2459294.6960 & +0.384 & 0.492 & 2459467.3194 & $-$3.766 & 0.869 & 2459595.2771 & +4.652 & 0.485 \\
2459297.6780 & +0.054 & 0.475 & 2459470.6830 & $-$6.312 & 0.593 & 2459598.2694 & +4.153 & 0.431 \\
2459299.6855 & +6.337 & 1.068 & 2459473.3117 & $-$6.361 & 0.522 & 2459601.2764 & +0.944 & 0.449 \\
2459302.6848 & +0.103 & 0.637 & 2459474.6869 & $-$10.119 & 0.479 & 2459604.2709 & +3.927 & 0.451 \\
2459303.5837 & $-$7.588 & 0.865 & 2459478.5186 & $-$4.955 & 0.496 & 2459607.3221 & +7.405 & 0.509 \\
2459305.5790 & $-$4.030 & 0.615 & 2459480.3140 & $-$4.552 & 0.393 & 2459609.2671 & +8.048 & 0.382 \\
2459307.6178 & $-$2.901 & 0.698 & 2459487.4964 & +6.290 & 1.263 & 2459612.3136 & $-$0.993 & 0.485 \\
2459310.6580 & +4.425 & 0.445 & 2459488.4313 & +3.564 & 0.381 & 2459616.3254 & +4.596 & 0.504 \\
2459313.5657 & +7.018 & 0.774 & 2459492.4203 & $-$5.829 & 0.373 & 2459619.2981 & $-$6.253 & 0.330 \\
2459328.6546 & +5.285 & 0.548 & 2459495.2957 & $-$11.457 & 0.369 & 2459626.0369 & $-$10.594 & 0.705 \\
2459342.6389 & +6.402 & 0.641 & 2459498.2894 & $-$10.241 & 0.510 & 2459631.2888 & $-$3.657 & 0.443 \\
2459346.3768 & +3.168 & 0.401 & 2459500.3403 & $-$13.020 & 0.818 & 2459634.2859 & $-$6.752 & 0.520 \\
2459355.0158 & +2.215 & 0.487 & 2459501.2820 & $-$6.113 & 0.452 & 2459641.7151 & $-$2.974 & 0.491 \\
2459365.6164 & +3.127 & 1.732 & 2459502.3190 & $-$2.655 & 0.496 & 2459662.6918 & $-$7.144 & 0.587 \\
2459367.5687 & $-$0.871 & 0.408 & 2459504.2666 & $-$3.567 & 0.466 & 2459666.6911 & $-$9.748 & 0.715 \\
2459373.3934 & $-$1.676 & 0.540 & 2459507.2627 & $-$0.907 & 0.580 & 2459669.6862 & $-$8.744 & 0.495 \\
2459377.3780 & +11.214 & 0.582 & 2459508.3210 & $-$0.200 & 0.623 & 2459674.6697 & $-$3.873 & 0.493 \\
2459383.3897 & +3.549 & 0.616 & 2459510.2857 & +0.040 & 0.539 & 2459677.6760 & $-$2.450 & 0.542 \\
2459387.3840 & +13.543 & 0.650 & 2459511.2587 & +0.520 & 0.506 & 2459685.6621 & $-$11.659 & 0.639 \\
2459389.5383 & +12.869 & 0.389 & 2459512.2578 & +2.370 & 0.530 & 2459688.6560 & +2.420 & 1.104 \\
2459392.3753 & +12.791 & 1.049 & 2459513.3204 & $-$2.351 & 0.504 & 2459694.6518 & $-$0.144 & 0.401 \\
2459394.5396 & +10.281 & 0.883 & 2459514.3508 & $-$3.551 & 0.381 & 2459698.6462 & +0.826 & 0.543 \\
2459398.3840 & +3.963 & 0.554 & 2459518.5403 & $-$3.703 & 1.406 & 2459703.6349 & $-$0.243 & 0.502 \\
2459403.3827 & $-$4.237 & 0.500 & 2459524.0678 & $-$7.178 & 0.355 & 2459706.6339 & $-$4.542 & 0.485 \\
2459406.3816 & +0.909 & 0.529 & 2459527.5743 & $-$15.719 & 0.390 & 2459709.6329 & $-$9.380 & 0.496 \\
2459409.4482 & +3.526 & 0.483 & 2459531.2550 & $-$14.428 & 0.769 & 2459712.4978 & $-$11.887 & 0.882 \\
2459412.6102 & +0.378 & 0.395 & 2459535.4527 & $-$9.660 & 0.485 & 2459712.5043 & $-$11.831 & 0.804 \\
2459414.4198 & +7.971 & 0.507 & 2459545.2460 & +9.500 & 1.351 & 2459715.6226 & $-$10.880 & 0.501 \\
2459417.3882 & +11.765 & 0.628 & 2459549.5484 & +5.063 & 0.485 & 2459718.5563 & $-$6.839 & 0.502 \\
2459418.6160 & +6.387 & 0.474 & 2459555.2462 & +2.905 & 1.378 & 2459721.5716 & $-$1.850 & 0.709 \\
2459421.3720 & +13.094 & 0.550 & 2459560.2449 & $-$4.001 & 0.481 & 2459726.6055 & $-$3.505 & 0.463 \\
2459424.3695 & +12.961 & 0.563 & 2459563.2451 & $-$2.109 & 0.461 & 2459729.5978 & +2.801 & 0.510 \\
2459428.4361 & +1.145 & 0.476 & 2459566.4067 & $-$5.687 & 0.511 & 2459732.6104 & $-$1.563 & 0.482 \\
2459433.3531 & $-$3.956 & 0.434 & 2459569.2364 & +1.956 & 0.535 & 2459735.6085 & $-$5.225 & 0.644 \\
\noalign{\smallskip}
\hline                                                                          
\end{tabular}           
\end{table}     

\end{appendix}

\end{document}